\documentclass[%
aps,
pra,%
amsmath,amssymb,showpacs,
reprint,%
floatfix,
twocolumn,
nofootinbib,
longbibliography%,
]{revtex4-2}

\usepackage[dvipsnames]{xcolor}
\usepackage{amsmath,amsfonts,amssymb}
\usepackage{graphicx}
\usepackage{physics}
\usepackage{hyperref}

\definecolor{darkblue}{rgb}{0.0,0.0,0.4}
\definecolor{darkgreen}{rgb}{0.0,0.4,0.0}

\hypersetup{
    colorlinks,
    linkcolor=black,
    citecolor=darkgreen,
    urlcolor=darkblue
}

\allowdisplaybreaks[3]

\begin{document}
	
	\title{Signatures for non-linear excitation of M\"ossbauer nuclei\\in the presence of propagation effects}
	
	\author{Deniz \surname{Adig\"uzel}}
	
	\author{Miriam \surname{Gerharz}}
	 
	\author{J\"org \surname{Evers}}
	 
	\affiliation{Max-Planck-Institut f\"ur Kernphysik, Saupfercheckweg 1, 69117 Heidelberg, Germany}
 
	\date{\today}
	
	\begin{abstract}
 
With the increasing number of resonant photons per pulse delivered by modern accelerator-based x-ray sources, stronger excitation of M\"ossbauer nuclei is expected to come within experimental reach. Here, we investigate signatures of nonlinear excitation of M\"ossbauer nuclei in the presence of propagation effects. To this end, we study the time- and position-resolved nuclear dynamics driven by strong, short x-ray pulses, combining numerical solutions of the Maxwell-Bloch equations with analytical models valid in limiting cases.
Our results generalize previous work on signatures of weak excitation at the onset of non-linear dynamics in thin targets without propagation effects. We propose two ratios of experimentally accessible observables that characterize the degree of nonlinear excitation even in the presence of propagation effects, and we map out their dynamics as a function of target thickness over the entire range of initial excitations, up to and beyond population inversion. Throughout this analysis, we observe an excitation-dependent temporal shift of the propagation-induced Bessel-type minima in the scattered intensity, and we show that this shift serves as a signature of the degree of nonlinear excitation. Finally, we show that spontaneous decay, which becomes increasingly important at strong excitation, causes this shift to saturate as full inversion is approached. This generalizes previous results obtained for vanishing spontaneous decay, and we map out in detail the transition from the decay-free to the strongly decaying case.

    \end{abstract}
	
\maketitle

\section{Introduction}

After its discovery in 1958~\cite{Moessbauer1958}, the Mössbauer effect rapidly became an important tool in many science fields~\cite{moessbauer_story}. The recoilless absorption and emission of $\gamma$-rays by nuclei bound in a solid lead to extremely narrow linewidths of the nuclear transitions which are susceptible to tiny energy shifts. This makes it possible to measure the nuclear hyperfine interactions~\cite{Wertheim1964_book,Röhlsberger_buch,Yoshida2021}.

Key applications revolve around probing the chemical, magnetic and electronic environment of atoms~\cite{Wertheim1964_book,Röhlsberger_buch,Yoshida2021}. However, the exceptionally narrow linewidths, high photon energies, coherent nature of the x-ray scattering, and versatile control techniques also render  Mössbauer nuclei a powerful platform for tests of fundamental physics~\cite{pound_rebka_original,Cranshaw1960,PoundSnider1965,Potzel1994,Kundig1963,Champeney1963,Kistner1967,Kholmetskii2008,Shvydko2023,Raizen2025,Safronova2018,Peik2021} and for nuclear quantum optics~\cite{inversion_d2,Adams2013,Rohlsberger2014,kuznetsova2017quantum,scientific_opp_XFEL,wong2021prospects,Adams2003,superradiance,Roehlsberger2010,Heeg2021,Palffy2009,Khairulin2021,Nuclear_quantum_memory,gerharz2025interfero,Shvydko1996,Heeg2015,Heeg2013,Roehlsberger2012,Vagizov2014,Kong2025,Lohse2026}.

On the other hand, the narrow linewidth implies that only a tiny fraction of the short, spectrally broad pulses delivered by accelerator-based x-ray sources is resonant with the nuclear transition. As a consequence, experiments with Mössbauer nuclei have so far been restricted to the linear low-excitation regime (LER). This poses a challenge for the development of advanced control and spectroscopy schemes with Mössbauer nuclei. Achieving higher excitation levels, or even nuclear population inversion, has therefore long been a central goal of the field~\cite{Baldwin1997,inversion_d1,inversion_d2,inversion_d3,Gerharz2025}.

At synchrotron radiation sources, the average number of nuclei excited per x-ray pulse is far below one. X-ray free-electron lasers (XFELs), with their substantially higher peak spectral flux, open up a qualitatively new regime with many excitations per pulse. Using self-amplified spontaneous emission (SASE), up to 68 nuclei were excited simultaneously in resonant diffraction from the Mössbauer transition of ${}^{57}$Fe~\cite{superradiance}. With self-seeded XFEL radiation, up to 900 signal photons were detected following a single x-ray pulse in nuclear forward scattering from ${}^{57}$Fe~\cite{single_shot}. In addition, the unprecedented average spectral flux of XFELs has enabled the resonant x-ray excitation of the ultra-narrow nuclear clock transition in ${}^{45}$Sc~\cite{Shvydko2023}.

Nevertheless, all of these experiments remained within the LER. Further advances are, however, anticipated in the near future, both on the source side, including novel concepts such as the x-ray free-electron laser oscillator (XFELO)~\cite{Kim2008,scientific_opp_XFEL,Rauer2026}, and on the target side, for example through x-ray focusing schemes~\cite{dominik_higherexcitation} or tapered waveguides~\cite{Chen2022}. Together, these developments are expected to substantially increase the number of resonant photons per pulse and the resulting nuclear excitation, opening up the possibility of driving M\"ossbauer nuclei beyond the LER.  Understanding the propagation of intense x-ray pulses through resonant media thus becomes essential for interpreting upcoming experiments.

\begin{figure*}
    \centering
    \includegraphics[width=0.99\linewidth]{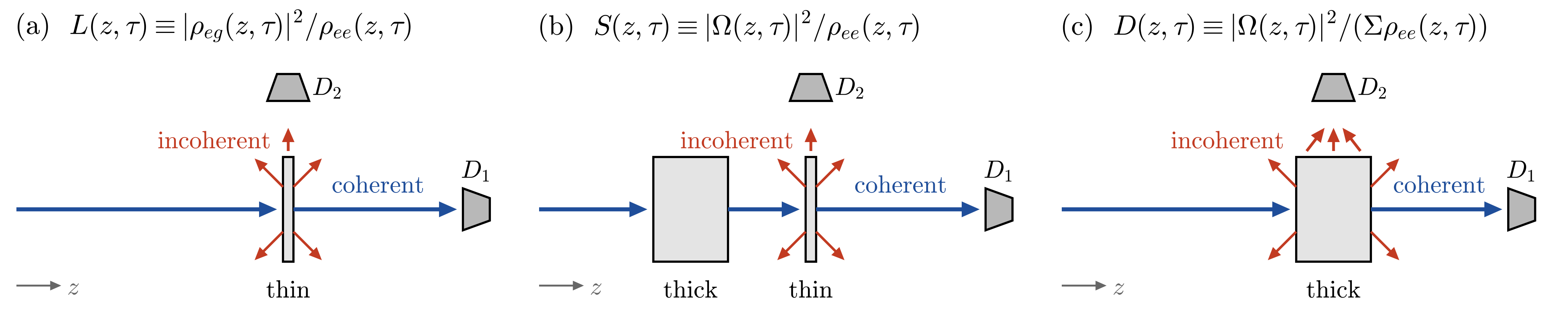}
    \caption{Overview of three experimental signatures investigated in this paper to explore  propagation effects beyond the linear excitation regime. Each panel shows the x-ray beam propagating through a different target arrangement, with detectors $D_1$ and $D_2$ recording the scattered light intensity in forward and sideway direction, respectively. 
    (a) The $L$ ratio defined in Eq.~(\ref{eq:ratio_L}) relates the nuclear coherence in a thin target slice to the excited-state population. The two quantities relate to the coherently and the incoherently scattered intensity. This measure, as introduced in Ref.~\cite{WE23}, applies in settings where propagation effects can be neglected. (b) The $S$ ratio (Eq.~\ref{eq:ratio_S}), as used in Ref.~\cite{PhysRevA.76.043811}, relates the coherent forward scattering from the entire target to the incoherent emission from a thin  slice at the target exit. It applies in two-target geometries — a main and a probe target — where the thinness of the probe makes it experimentally feasible to measure the incoherently scattered light separately. (c) The $D$ ratio (Eq.~\ref{eq:ratio_D}) is more easily accessible, and relates the coherent forward scattering signal to the total incoherently scattered light. }
    \label{fig:overview_bild}
\end{figure*}

This prompts the question for methods to detect and diagnose higher excitation of M{\"o}ssbauer nuclei, ideally operating from the onset of non-linear excitation slightly beyond the LER up to inversion and beyond. Recently, signatures for non-linear excitation in nuclear forward scattering were investigated in the limit of a thin target~\cite{WE23}. It could be shown that the ratio of coherent and incoherent emission remains constant within the LER, but becomes time-dependent in leading order beyond the LER. Also a matrix-product-state approach has been considered to investigate the dynamics at higher excitation~\cite{Kong2025}. In the limit of moderate couplings between the nuclei, signatures of the non-linear excitation were derived for arbitrary excitations using a cumulant expansion approach, however, without analyzing propagation effects~\cite{Gerharz2025}.

Here, we investigate signatures of the nonlinear excitation of M\"ossbauer nuclei in the presence of propagation effects. To this end, we study the time- and position-resolved nuclear dynamics driven by strong, short x-ray pulses. We model the propagation through the target by combining a master-equation description of the nuclei with a wave equation for the x-ray field. In addition to numerical results, we derive two analytical models that are valid in complementary limiting cases of interest.
Our analysis recovers previous results for thin targets and generalizes them to include propagation effects and stronger excitation. We propose two ratios of experimentally accessible observables and show that they allow one to characterize the degree of nonlinear excitation even in the presence of propagation effects. We interpret the time evolution of these ratios by analyzing the nuclear population dynamics and the coherently scattered light separately. Already in the low-excitation limit, propagation effects manifest themselves through so-called dynamical Bessel-beat minima. Towards higher excitation, we observe characteristic shifts of these minima to later times and show how they can be used to diagnose the degree of excitation in the presence of propagation effects. Finally, we investigate the influence of spontaneous decay on the observables, which becomes increasingly important as the excitation grows. We find that a nonzero spontaneous decay rate causes the temporal shifts of the Bessel minima to saturate as full inversion is approached. This result generalizes previous work in the limit of vanishing spontaneous decay~\cite{BC69}, and we map out in detail how the observables evolve from this decay-free case to the strongly decaying case.

 The manuscript is organized as follows. In Sec.~\ref{section:background}, we discuss our model and provide the theoretical background for the analysis. In particular, in Sec.~\ref{sec:models}, we  discuss analytical models valid in the limit of low excitation, in the limit of zero decay, and in a region around full inversion. The main observables studied in the following sections are defined in Sec.~\ref{section:observables}. In Sec.~\ref{section:propeffectsLER}, we discuss propagation effects at the onset of non-linear excitation. The following two sections continue the analysis at intermediate excitation (Sec.~\ref{section:farbeyondLER}) and around inversion (Sec.~\ref{section:popinv_beyond}).  Sec.~\ref{section_nonlinearsignature} analyzes the time-shifts of the dynamical Bessel beats as a signature for nonlinear excitation in the presence of propagation effects. Finally, Sec.~\ref{section_discussion} discusses and summarizes the results.

\section{Theoretical approach}\label{section:background}

In this Section, we introduce the theoretical model used to describe the propagation of the x-ray pulses through the nuclear medium, as well as the observables considered throughout the analysis. We also discuss analytical models of the problem in certain limiting cases. Finally, we introduce the observables considered throughout the analysis. They relate to three experimental settings, which are schematically sketched in Fig.~\ref{fig:overview_bild}. Next to the case (a) of a thin target considered previously~\cite{WE23}, we introduce two other measurement schemes in (b,c) which generalize (a) to thicker targets with propagation effects.

\subsection{Model}

We model the individual nuclei as two-level systems with ground state $\ket{g}$ and excited state $\ket{e}$. The nuclear dynamics is governed by the master equation~\cite{Scully_Zubairy_1997,KH14,PhysRevA.91.063803,lentrodt2021ab}
\begin{equation}
\label{master_eq}
    \frac{d}{dt}\hat{\rho}
    =
    \frac{1}{i\hbar}
    [\hat{H},\hat{\rho}]
    + \mathcal{L}[\hat{\rho}] 
\end{equation}
characterizing the time evolution of the nuclear density operator $\hat \rho$. The coherent dynamics follows the Hamiltonian~\cite{Scully_Zubairy_1997,KH14,PhysRevA.91.063803,lentrodt2021ab}
\begin{equation} \label{eq:H_0}
    H = H_{\mathrm{atom}} + V = \hbar \omega_0 \ket{e} \bra{e} - \hat{d} \Vec{E}(t) \, . 
\end{equation}
Here, $H_{\mathrm{atom}}$ is the free Hamiltonian of the atom where the excited-state energy $E_e $ coincides with the transition energy $\hbar \omega_0$ since we chose the ground state energy $E_g = 0$. The second term describes the light-matter coupling in dipole approximation, with nuclear dipole operator $\hat{d}$. The electric field $\vec{E}(t)$ is chosen as,
\begin{equation}\label{eq:electric_field}
    E(z,t) = \frac{E_0(t)}{2} \;  e^{-i(\nu t -k z)} + \;\; \textrm{c.c.}\, ,
\end{equation} 
where $E_0(t)$ is a slowly-varying amplitude, $\nu$  the carrier frequency, and $k$ is the wave number. 

The incoherent dynamics is characterized by the Lindbladian~\cite{Scully_Zubairy_1997,KH14,PhysRevA.91.063803,lentrodt2021ab}
\begin{equation}
\label{lindbladian}
    \mathcal{L}[\hat{\rho}]
    =
    \gamma
    \left[
        \sigma^{-}\hat{\rho}\sigma^{+}
        - \frac{1}{2}
        \left\{
            \sigma^{+}\sigma^{-},
            \hat{\rho}
        \right\}
    \right] \, ,
\end{equation}
where $\gamma$ is the decay rate, and $\sigma^{+} = \ketbra{e}{g}$ and $\sigma^{-} = \ketbra{g}{e}$ are the nuclear raising and lowering operators, respectively.

Within the rotating-wave approximation, the equations of motion for the density matrix elements $\rho_{ij} = \bra{i}\hat \rho\ket{j}$ evaluate to
\begin{subequations}
\begin{align}
    \frac{d\rho_{ee}}{d\tau} &= -\frac{\gamma}{\gamma_0} \rho_{ee}(\tau) +  \mathfrak{Im}  \left[ \frac{\Omega^*(\tau)}{\gamma_0} \, \rho_{eg}(\tau) \right]\, , \label{rhoee_tau} \\
    \frac{d\rho_{gg}}{d\tau} &= +\frac{\gamma}{\gamma_0}  \rho_{ee}(\tau) -  \mathfrak{Im}  \left[ \frac{\Omega^*(\tau)}{\gamma_0} \, \rho_{eg}(\tau) \right]\, ,\label{rhogg_tau} \\
    \frac{d\rho_{eg}}{d\tau} &=  \left( -\frac{1}{2}\frac{\gamma}{\gamma_0} + i\frac{\Delta}{\gamma_0}\right) \rho_{eg}(\tau) -    \frac{i}{2}\frac{\Omega(\tau)}{\gamma_0} W(\tau) \label{rhoeg_tau}\, , \\
    \rho_{eg}(\tau) &= \rho^*_{ge}(\tau)\, . \label{rhoge_tau}
\end{align}
\end{subequations}
Here, we have introduced the dimensionless time $\tau = \gamma_0\, t$, where $\gamma_0$ corresponds to the natural decay rate of the nuclear transition.  $W(t) =  \rho_{ee}(t) -\rho_{gg}(t)$ is the population inversion between ground and excited state, and $\Delta = \nu - \omega_0$ the detuning between light field and nuclear resonance. $\mathfrak{Im}(\cdot)$ denotes the imaginary part. The light-matter coupling is quantified by the Rabi frequency 
\begin{equation}
    \Omega(t) = \frac{d_{eg}}{\hbar} E_0(t) \; , \label{rabi_omega}
\end{equation}
with dipole matrix element $d_{eg}$ and reduced Planck constant $\hbar$.  Due to the rescaling of time, also the other model parameters in the equations of motion become dimensionless, 
\begin{equation}
    \Tilde{\Omega}(\tau) = \frac{\Omega(\tau)}{\gamma_0}, \quad \Tilde{\gamma} = \frac{\gamma}{\gamma_0},\quad \Tilde{\Delta} = \frac{\Delta}{\gamma_0}\, .
\end{equation}
In the numerical analysis, we will work with the rescaled quantities, but omit the tildes for notational clarity.

In order to calculate the propagation of the light field through an ensemble of nuclei, we employ the Maxwell-Bloch-equations in slowly-varying envelope approximation~\cite{Scully_Zubairy_1997,PhysRevB.59.9132},
\begin{equation} \label{waveeq}
    \left(\frac{\partial}{\partial z} + \frac{1}{c_0} \frac{\partial}{\partial t} \right) \Omega(z,t)= i\eta \rho_{eg}(z,t) \, .
\end{equation}
In this equation for the propagation of the field, the nuclear dipole moment governed by the coherence $\rho_{eg}$ acts as a source term, and in turn is determined by the action of the propagating field onto the nuclear state characterized by the density matrix. $\eta$ is a coupling parameter.

\subsection{Quantifying the degree of excitation }
To quantify the excitation of the nuclei, we employ the pulse area
\begin{equation} \label{pulse-area}
    \mathcal{A}(t) = \int_{t_0}^t |\Omega(t^\prime)| \, \mathrm{d}t^\prime \, .
\end{equation}
For nuclei initially in the ground state and within the limiting case of resonant driving and negligible incoherent dynamics $\gamma = 0$, the Bloch equations are solved using the area theorem~\cite{Allen1987_BOOK} to give
\begin{subequations}
\begin{align}
    \rho_{ee}(t) &= \sin^2 \left[\frac{1}{2} \mathcal{A}(t) \right] \label{pulsearea_rhoee} \,,\\
    \rho_{eg}(t) &= \frac{i}{2} e^{-i\phi} \sin\left[ \mathcal{A}(t) \right]\, . \label{pulsearea_rhoeg}
\end{align}
\end{subequations}
For example, a so-called $\pi$-pulse with pulse area $\mathcal{A} = \pi$ fully transfers the nuclei from the ground to the excited state $\rho_{ee}=1$. Note that  $\phi$ denotes the phase imprinted onto the nuclear coherence by the applied light field. The LER corresponds to $\mathcal{A}\ll 1$, where in leading order only the coherence $\rho_{eg}$ is non-zero.

\subsection{Analytical models in limiting parameter cases\label{sec:models}}

\subsubsection{Low excitation regime $\mathcal{A} \ll 1$ \label{ana-ler}}

Because of the narrow nuclear linewidth, present-day experiments operate in the low-excitation regime (LER) characterized by $\rho_{ee} \approx 0$. In this LER, the equation of motion for the nuclear coherence $\rho_{eg}(t)$ decouples from those for the nuclear state populations, and the model can be analytically solved~\cite{KH14, reiser2014, adiguezel_BA}. The  field propagated to position $z$ inside the nuclear medium
\begin{equation}\label{E_conv}
    E(t,z) = R(t) \ast E(t,0)
\end{equation}
is given by a convolution of the incident field $E(t,0)$ at the medium entry at $z=0$ with a response function given by~\cite{PhysRev.120.513,YuKagan_1979,Hannon1999,Röhlsberger_buch}
\begin{equation} \label{responsefunction}
    R(t) = \delta(t) - \sqrt{\frac{b}{t}} J_1(2\sqrt{b t}) e^{-i\Delta t} e^{-\frac{\gamma t}{2}} \theta(t)\, .
\end{equation}
Here, the first ``prompt'' contribution $\delta(t
)$ describes the propagated incident pulse without interaction with the nuclei, whereas the second term describes the nuclear-scattered contribution (note that here we have neglected a retardation correction $\sim z/c_0$ to the time, with $c_0$ the speed of light). The optical thickness of a medium with physical thickness $d$ is characterized by the parameter $b$, given by~\cite{PhysRev.120.513,YuKagan_1979,Hannon1999,Röhlsberger_buch}
\begin{equation}
    b = \frac{\eta \, d}{2} = \frac{\pi \rho}{2 k_0^2} \frac{f_{\mathrm{LM}}}{(1+\alpha)} \frac{2I_{e} +1}{2 I_{g}+1} \gamma d \, .
\end{equation}
Here, $\rho$ denotes the nuclear density, $k_0$ the transition wave number, $f_{\mathrm{LM}}$ the Lamb--Mössbauer factor, $\alpha$ the internal conversion coefficient, and $I_{e/g}$ the spins of the excited and ground states, respectively. For $\alpha$-Fe enriched in $^{57}\mathrm{Fe}$, the thickness parameter can be calculated as \cite{adiguezel_BA}
\begin{equation}
    d = 0.249\,\mu\mathrm{m} \cdot b\,[\gamma_0]\, . \label{eq:relation-b-d}
\end{equation}
For higher $b > 1$, due to multiple scattering, the response function comprises a Bessel-function contribution. In the thin-target limit $b t\ll 1$, it can be approximated by an exponential decay. 

Note that we chose $\alpha$-Fe as the archetypal example, although it exhibits a magnetic hyperfine splitting. We chose not to include the additional hyperfine structure in our analysis in order to reveal the role of propagation effects at higher excitation more clearly. Corresponding experiments could be performed using enriched single-line absorbers, such as stainless steel or potassium ferrocyanide (K$_4$[Fe(CN)$_6$]·3H$_2$O). In these cases, the relationship between the thickness parameters $b$ and the actual target thicknesses in Eq.~(\ref{eq:relation-b-d}) assume different numerical values.

Analogously, Eq.~(\ref{waveeq}) can  be solved for $\rho_{eg}$ in the LER, yielding the dynamics of the dipole moments in the target as
\begin{equation}
    \rho_{eg}(t) = \frac{i}{2} e^{t (i\Delta - \frac{\gamma}{2})} J_0(2\sqrt{bt}) \, . \label{rhoegana}
\end{equation}
Note that the response function in Eq.~\eqref{responsefunction} is governed by a Bessel function of order $1$, whereas  $\rho_{eg}(t)$ in Eq.~\eqref{rhoegana} contains a Bessel function of order 0. This difference in the temporal dynamics will be relevant in the later analysis. 

For the results presented below, we numerically solve the Maxwell--Bloch equations using the method-of-lines~\cite{schiesser1991,Method_of_lines}. The numerical calculations employ a temporally short incident pulse, which is also included in the corresponding analytical result via the convolution  Eq.~\eqref{E_conv}. We focus on parameters for the most commonly used $\alpha$-Fe, with thickness specified via the  physical thickness $d$ rather than the thickness parameter $b$.

\subsubsection{Nonlinear pendulum model in the limit $\gamma\to 0$ \label{sec:pendulum}}

In order to interpret our numerical results below, we derive a model for the dynamics in the absence of spontaneous decay ($\gamma = 0$)~\cite{BC69}. Assuming further resonant light fields $(\Delta=0)$ and initially real-valued $\Omega$,  the relevant equations of motion become
\begin{align}
 \frac{d\rho_{ee}}{d t} &=  \Omega(t)\mathfrak{Im}  \left[ \, \rho_{eg}(t) \right]\, , \label{eq:firstpendulum}\\
 \frac{d}{dt} \mathfrak{Im}  \left[ \, \rho_{eg}(t) \right]&= -    \frac{1}{2} \Omega(t) \left[2 \rho_{ee}(t) - 1\right]\,.   
\end{align}
Note that $\mathfrak{Re}  \left[ \, \rho_{eg}(t) \right]$ remains zero. Combining these two equations, 
\begin{align}
\frac{d}{dt}\left[ \left(\mathfrak{Im}  \left[ \, \rho_{eg}(t) \right]\right)^2 + \left( \rho_{ee}(t) - \frac{1}{2}\right) \right ]=0\,,
\end{align}
such that the atomic state remains pure and the length of the Bloch vector representing the state preserves its length. Hence, it  can be parametrized by a Bloch angle $\phi(z,t)$ as 
\begin{align}
    \rho_{ee}(z,t)&=\sin^2\!\left(\frac{\phi(z,t)}{2}\right)\,,\\[2ex]
    \rho_{eg}(z,t)&=\frac{i}{2}\sin\phi(z,t), \label{eq:phi}
\end{align}
and with population inversion $W=\rho_{ee}-\rho_{gg} =-\cos\phi$. Inserting Eqs.~(\ref{eq:phi}) into Eq.~(\ref{eq:firstpendulum}) yields a relation between the propagated field and the angle,
\begin{equation}
    \Omega=\frac{\partial\phi}{\partial t }\,. \label{eq:angle}
\end{equation}
In a co-moving frame $\bar t = t - z/c_0$, the Maxwell--Bloch equations~(\ref{waveeq}) become
\begin{equation}
    \frac{\partial^2\phi}{\partial z\,\partial \bar t}
    =-\frac{\eta}{2}\sin\phi.
\end{equation}
Assuming an instantaneous excitation at time $\bar t=0$, and introducing the variable $x=\sqrt{2\eta z \bar t}$, the propagation problem can be rewritten as~\cite{BC69},
\begin{subequations}\label{eq:nonlinear-pendulum-model}
\begin{align}
    \phi''(x)&+\frac{1}{x}\phi'(x)+\sin\phi(x)=0\,,\\[2ex]
    \phi(0)&=A\,,\quad \phi'(0)=0\,,
\end{align}
\end{subequations}
where primes denote derivatives with respect to $x$. This equation can be interpreted as describing a nonlinear pendulum with an effective damping coefficient $1/x$. Note that this damping arises from the propagation rather than from spontaneous decay which is absent due to the assumption $\gamma=0$. Also, in the limiting case of low excitation, $\sin \phi(x) \approx \phi(x)$ and the response formalism results are recovered.  

At the target exit $z=d$, the Rabi frequency follows from Eq.~(\ref{eq:angle}) as given by
\begin{equation}
    \Omega(d,\bar t)=\frac{\partial x}{\partial \bar t} \frac{\partial \phi}{\partial x} = \frac{2b}{x_d}\phi'(x_d)\,,
\end{equation}
where $x_d=2\sqrt{b \bar t}$ with $b = \eta d/2$. We therefore find that intensity minima $\Omega = 0$  corresponds to the turning points $x_n$ of the pendulum $\phi'(x_n) = 0$. The corresponding time at which the minimum occurs depends on the initial degree of excitation, and is
\begin{equation}
   \bar t_n^{\mathrm{pend}}(\mathcal{A})=\frac{x_n^2(\mathcal{A})}{4b}.
    \label{eq:pendulum-beat-times}
\end{equation}
Here, $x_n(\mathcal{A})$ is the $n$th intensity minimum or pendulum turning point after an initial excitation $\mathcal{A}$. 
In the weak-excitation limit, $\sin\phi\simeq\phi$ and the solution of Eq.~(\ref{eq:nonlinear-pendulum-model}) reduces to $\phi(x)=\mathcal{A} J_0(x)$. The time derivative in Eq.~(\ref{eq:angle}) then yields the well-known dependence of the outgoing field on the Bessel function $J_1$. In this linear case, the dynamical beat minima hence become $t_n=j_{1,n}^2/(4b)$, where $j_{1,n}$ is the $n$th positive root of $J_1$.

With increasing excitation towards $A=\pi$, the nonlinear restoring force delays the turning points and hence shifts the minima to later times. 

Note that this model predicts a diverging delay as $\mathcal{A}$ approaches $\pi$, where the pendulum reaches its unstable equilibrium. We will show below using numerical simulations that the model assumption $\gamma=0$ becomes invalid for the nuclear forward scattering case discussed here in this parameter regime.

\subsubsection{Linearization around inversion $\mathcal{A} =\pi$\label{sec:linearized}}
In the previous Sec.~\ref{sec:pendulum} we found that in the presence of spontaneous decay, the pendulum description breaks down sufficiently close to inversion. Therefore, in the following, we derive an alternative analytical model which is valid in this limiting case.

We start from the equation of motion for the population inversion. Using $W=2\rho_{ee}-1$ and a real Rabi frequency $\Omega$, Eq.~(\ref{rhoee_tau}) can be rewritten as
\begin{equation}\label{eq:model-b-inversion_derivation}
    \frac{\partial W}{\partial \bar t} = -\gamma\,(W+1) + 2\,\Omega\,\mathfrak{Im}\!\left[\rho_{eg}\right]\,,
\end{equation}
where the first term describes spontaneous decay and the second term the coupling to the field via the coherence.
After an initial excitation close to inversion $\mathcal{A}\simeq \pi$, from Eq.~(\ref{pulsearea_rhoeg}) we find that the coherence $\rho_{eg}$ is small, although the excited-state population $\rho_{ee}$  is large. Neglecting the second-order contribution involving  the coherence in Eq.~(\ref{eq:model-b-inversion_derivation}) and solving the differential equation, the inversion is approximated by
\begin{equation}
    W(\bar t)=(1-\cos \mathcal{A})e^{-\gamma \bar t}-1.
    \label{eq:model-b-inversion}
\end{equation}
Note that in this limit, the inversion is the same for all positions in the sample.  This holds for all times only as long as the neglected coupling term in Eq.~(\ref{eq:model-b-inversion_derivation}) remains small; we quantify this condition at the end of this subsection. Rewriting the Maxwell-Bloch equations in the co-moving frame, we find
\begin{align}
    \frac{\partial}{\partial z }\Omega = i\eta \rho_{eg}\,. \label{eq:co-mov}
\end{align}
In order to remove the damping contributions, we introduce 
\begin{align}
\rho_{eg}(z,\bar t) &= i\, s(z, \bar t) \, e^{-\frac{1}{2}\gamma \bar t}\,, \label{eq:trans-rho}\\[2ex]
\Omega(z,\bar t) &= \tilde \Omega(z,\bar t) e^{-\frac{1}{2}\gamma \bar t}\,.
\end{align}
Rewriting  Eqs.~(\ref{rhoeg_tau}) and (\ref{eq:co-mov}) in terms of these new variables, we obtain
\begin{align}
 \frac{\partial s}{\partial \bar t} &= -\frac{1}{2} \: \tilde \Omega \: W\,,\quad
 \frac{\partial \tilde \Omega}{\partial z} = -\eta \: s\,,
\end{align}
and hence
\begin{align}
 \frac{\partial^2 s}{\partial z\partial \bar t} = \frac{\eta}{2} \: s \: W\,.
\end{align}
This is an equation for the scaled coherence in the medium, as function of the inversion. Introducing the integrated inversion 
\begin{equation}
    \mathcal{I}(\bar t)=\int_0^{\bar t} W(t')\,dt'
    =\frac{1-\cos \mathcal{A}}{\gamma}\left(1-e^{-\gamma \bar t}\right)- \bar t,
    \label{eq:model-b-integrated-inversion}
\end{equation}
the coherence equation simplifies to
\begin{align}
 \frac{\partial^2 s}{\partial z\partial \mathcal{I}} = \frac{\eta}{2} \: s \,.
\end{align}
The solution of this equation with initial condition $s = \frac{1}{2}\sin\mathcal{A}$ is
\begin{align}
    s(z, \bar t) = \frac{1}{2} \sin(\mathcal{A}) I_0\left( \sqrt{2 \eta z \mathcal{I}} \right)\,,
\end{align}
where $I_0$ is the modified Bessel function of first kind. Using Eq.~(\ref{eq:trans-rho}) and integrating Eq.~(\ref{eq:co-mov}) over the medium length then yields
\begin{equation}
    \Omega(d,\bar t)=- 2b\sin \mathcal{A}\,e^{-\gamma \bar t/2} \frac{I_1(q)}{q},
    \qquad q=2\sqrt{b\,\mathcal{I}(\bar t)}\,.
    \label{eq:model-b-field}
\end{equation}
As long as the integrated inversion $\mathcal{I}>0$, the field continues growing. It reaches its maximum at $\gamma \bar t = \ln 2$ for $\mathcal{A} = \pi$, and becomes negative at approximately $\gamma \bar t \approx 1.59$. For $\mathcal{I}<0$, the argument of the modified Bessel function becomes imaginary and the ratio $I_1(q)/q$ reduces to the corresponding ordinary Bessel-function ratio $J_1(q')/q'$ with $q'=2\sqrt{ b |\mathcal{I}|}$. Hence, the propagated field has minima at the roots of the Bessel function $q' = j_{1,n}$:
\begin{align}
    4b |\mathcal{I}| = j_{1,n}^2 
\end{align}
Using Eq.~(\ref{eq:model-b-integrated-inversion}) and solving for the times $\bar t_n$ at which minima occur, we find
\begin{equation}
    \bar t_n(A)=\frac{1}{\gamma}
    \left[a+c_n+\mathcal{W}_0\!\left(-a e^{-(a+c_n)}\right)\right],
    \label{eq:model-b-beat-times}
\end{equation}
with
\begin{equation}
    a=1-\cos \mathcal{A}\,,\qquad c_n=\frac{\gamma j_{1,n}^2}{4b}\,.
\end{equation}
Here, $\mathcal{W}_0$ denotes the principal branch of the Lambert $W$ function. In contrast to the decay-free pendulum model, these minimum times approach finite values as the excitation approaches inversion, $\mathcal{A}\to\pi$. This reflects the loss of inversion through spontaneous decay before a delayed collective burst can develop. In the limit $\mathcal{A}\to2\pi$, the medium is instead prepared close to its ground state, and the expression recovers the ordinary linear beat times $\bar t_n=j_{1,n}^2/(4b)$. Note that at exactly $\mathcal{A}=\pi$ or $\mathcal{A}=2\pi$, the ideal instantaneous-pulse model has no emitted field. In this case, the predicted times are understood as limits from neighboring pulse areas rather than isolated minima of a nonzero signal.

We can now estimate when the neglected term in Eq.~(\ref{eq:model-b-inversion_derivation}) is indeed small. Integrating $\partial_z\tilde\Omega=-\eta s$ up to a position $z$ with the solution for $s$ gives
\begin{equation}
    \tilde\Omega(z,\bar t) = -\eta z\,\sin\mathcal{A}\,\frac{I_1(q_z)}{q_z}\,,
    \qquad q_z=\sqrt{2\eta z\,\mathcal{I}(\bar t)}\,,
\end{equation}
which reduces to Eq.~(\ref{eq:model-b-field}) for $z=d$. Combining this with Eq.~(\ref{eq:trans-rho}), the neglected term becomes
\begin{equation}
    2\,\Omega\,\mathfrak{Im}\!\left[\rho_{eg}\right] = 2\,\tilde\Omega\, s\, e^{-\gamma \bar t}
    = -\eta z\,\sin^2\!\mathcal{A}\;e^{-\gamma \bar t}\,\frac{I_0(q_z)\,I_1(q_z)}{q_z}\,,
\end{equation}
which is of second order in $\sin\mathcal{A}\simeq\pi-\mathcal{A}$, but grows with $z$. To first order, it shifts the inversion by
\begin{equation}
    \delta W(z,\bar t) = -\eta z\,\sin^2\!\mathcal{A}\; e^{-\gamma \bar t}\int_0^{\bar t}\frac{I_0(q_z(t'))\,I_1(q_z(t'))}{q_z(t')}\,\mathrm{d}t'\,.
\end{equation}
For small $q_z$, $I_0I_1/q_z\to 1/2$ and $\delta W\approx -\tfrac{1}{2}\eta z\,\sin^2\!\mathcal{A}\;\bar t\,e^{-\gamma\bar t}$, which is at most $\sim b\sin^2\!\mathcal{A}/(e\gamma)$ at $z=d$. Where $q_z$ becomes large, the exponential growth of $I_0I_1$ enhances the correction. The position-independent inversion~(\ref{eq:model-b-inversion}) is therefore valid for all times only if $|\delta W|\ll 1$, which requires $|\pi-\mathcal{A}|$ to be sufficiently small.

\subsection{Observables}\label{section:observables}
After having presented the theoretical model and its analytical solution in  limiting cases, we now turn to the observables studied below. In a typical NFS experiment, the standard observable is the light coherently scattered in forward direction. In our model, this observable after a propagation length $z$ through the nuclear medium is proportional to $\Omega(z, \tau)$. Behind the medium, neglecting the additional phase evolution due to the vacuum propagation to the detector, the coherent forward scattering is given by $\Omega(d, \tau)$, with $d$ the physical thickness of the target.

\begin{figure}[t]
    \centering
    \includegraphics[width = \columnwidth]{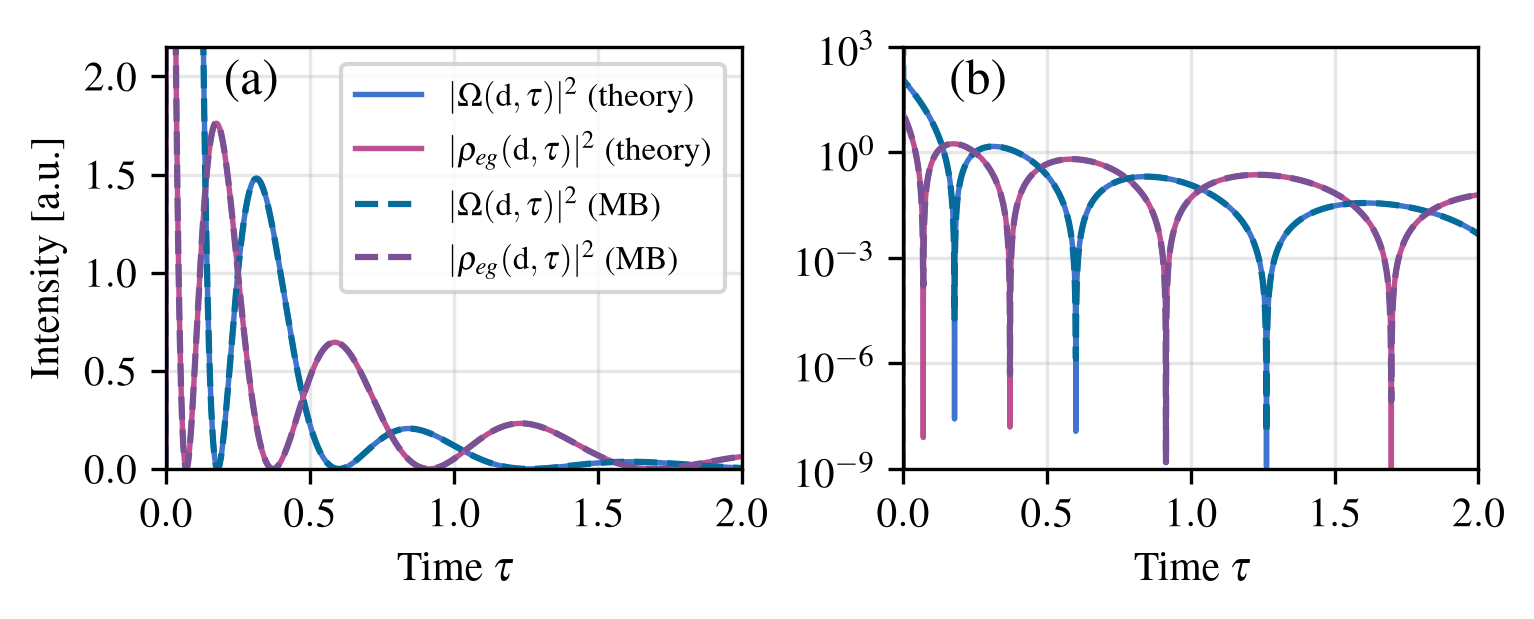}
    \caption{Propagated nuclear forward scattering field $\Omega(d,\tau)$ and nuclear coherence in the exit layer  $\rho_{eg}(d,\tau)$. The two panels show the results on  (a) a linear and (b) a logarithmic scale.  Results are shown for an $\alpha$-Fe target of thickness $d = 5\,\mu\mathrm{m}$ ($b = 20.08$).  Both panels compare analytical solutions (solid lines) and numerical solutions of the Maxwell-Bloch equations (dashed lines) in the LER with $\mathcal{A} = 0.01\pi$. The analytical curves (theory) are obtained from the response function in Eq.~\eqref{responsefunction} and the expression for $\rho_{eg}$ in Eq.~\eqref{rhoegana}.}
    \label{fig:benchmark}
\end{figure}

The previous work~\cite{WE23} considered the limit of thin targets, in which propagation effects are neglected. As a result, the coherent forward scattering was characterized only by the source term $\rho_{eg}$ entering the Maxwell--Bloch equations. In order to compare with these results, we also analyze $\rho_{eg}(d,\tau)$.

Another observable is the incoherently scattered light, which is governed by the nuclear excited-state population $\rho_{ee}(z,\tau)$ emitted by the medium's part at position $z$~\cite{Agarwal1974, qunatuminterference,PhysRevA.76.043811}. Note that this can in principle be measured experimentally by decomposing a thicker medium into a stack of spatially-separated thin target foils~\cite{PhysRevA.76.043811}. However, a more accessible observable is the total emission from the sample, $\int_0^d \rho_{ee}(z,\tau) dz$, which we denote as $\Sigma \rho_{ee}(d,\tau)$.

\begin{figure}[t]
    \centering
    \includegraphics[width=\columnwidth]{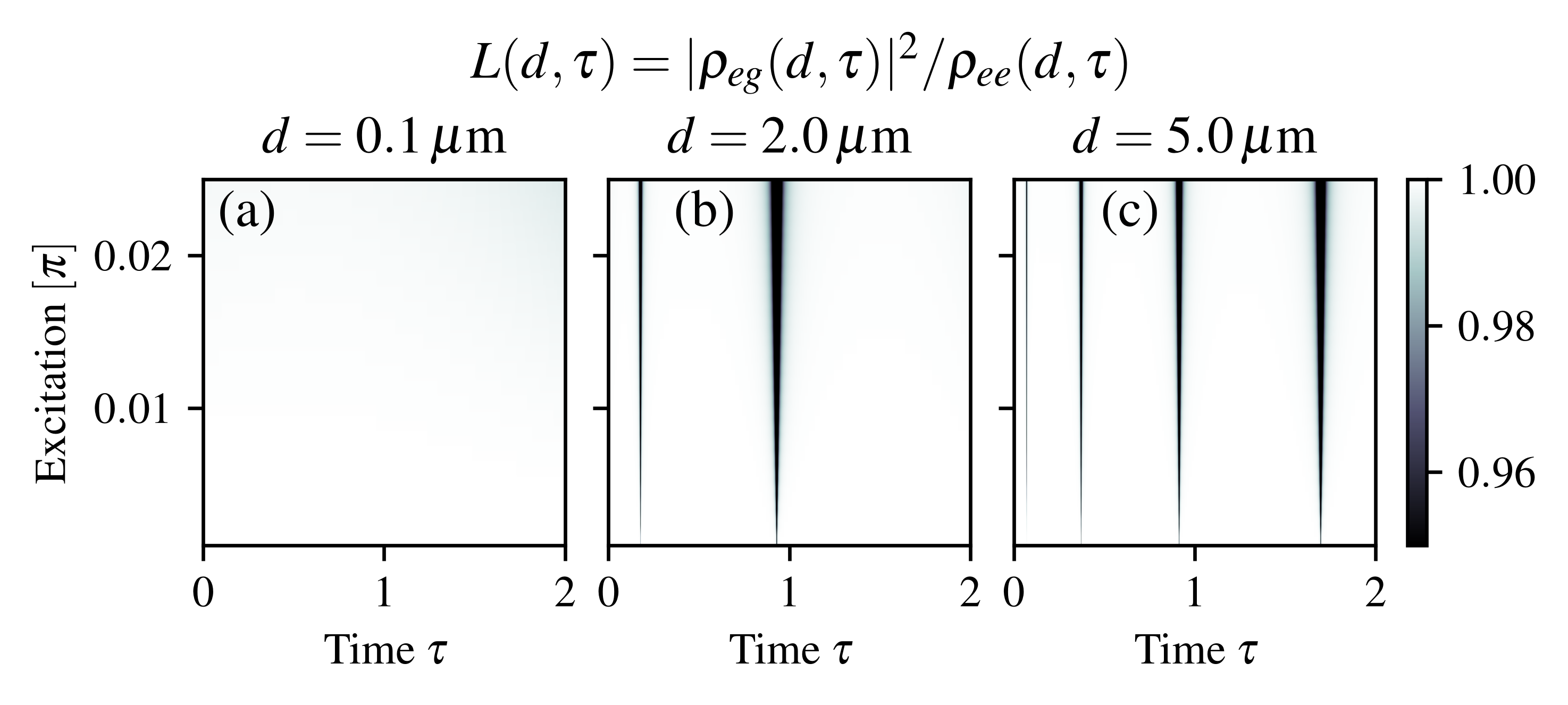}
    \caption{Ratio $L(d,\tau) = |\rho_{eg}(d, \tau)|^2/\rho_{ee}(d, \tau)$ between the nuclear coherence and the excited-state population at the target's exit, in the low-excitation 
    regime (LER). Results are shown for sample thicknesses (a) $0.1\,\mu\mathrm{m}$, (b) $2\,\mu\mathrm{m}$, and (c) $5\,\mu\mathrm{m}$ (left to right). }
    \label{fig:ratio_L_2D}
\end{figure}
\begin{figure}[t]
    \centering
    \includegraphics[width=\columnwidth]{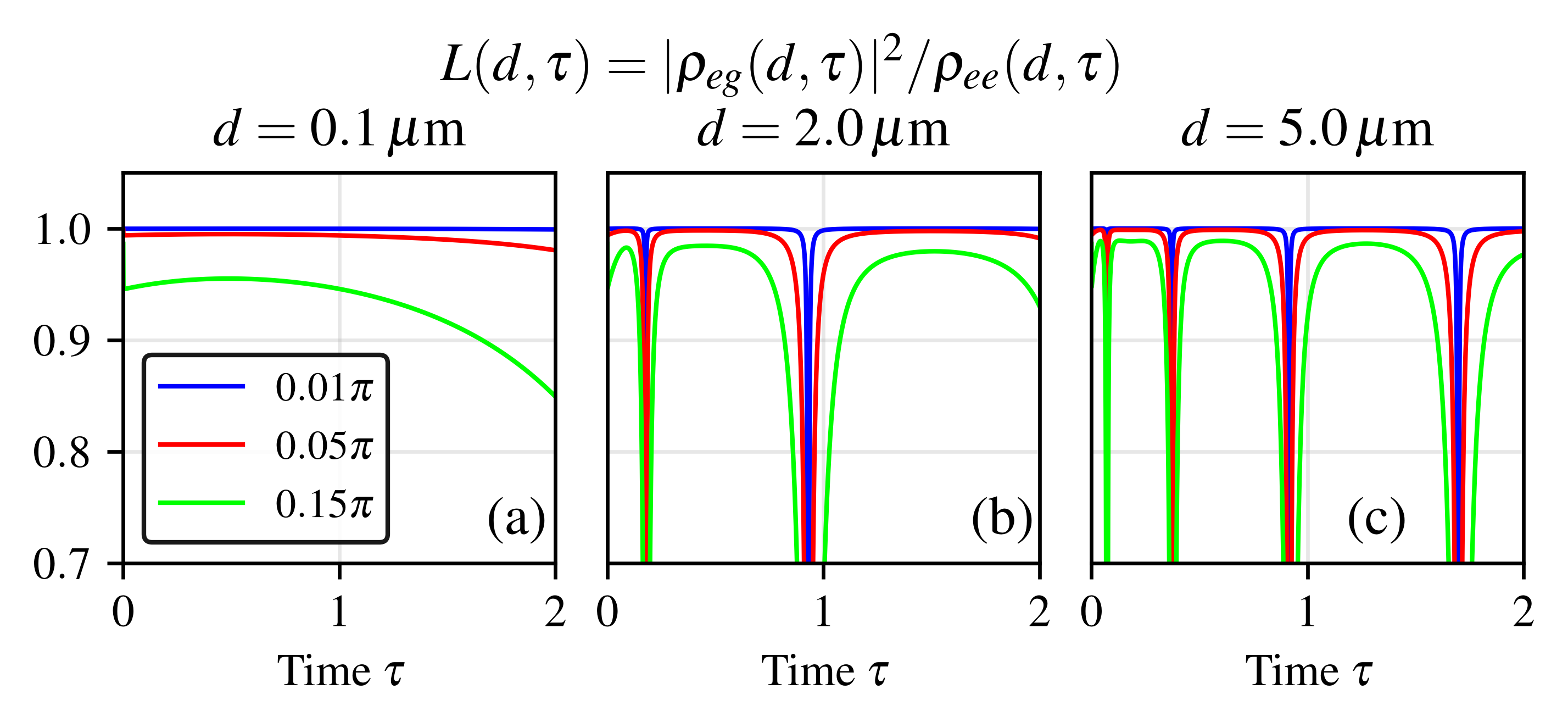}
    \caption{Ratio $L(d,\tau) = |\rho_{eg}(d, \tau)|^2/\rho_{ee}(d, \tau)$ at different excitation conditions. The three panels show sample thicknesses (a) $0.1\,\mu\mathrm{m}$, (b) $2\,\mu\mathrm{m}$, and (c) $5\,\mu\mathrm{m}$ as in Fig.~\ref{fig:ratio_L_2D}. The three curves compare the LER ($\mathcal{A} = 0.01~\pi$, a section through Fig.~\ref{fig:ratio_L_2D}) with two excitation conditions slightly beyond the LER ($\mathcal{A} = 0.05~\pi$, $\mathcal{A} = 0.15~\pi$). }
    \label{fig:ratio_L_2D_lineout}
\end{figure} 

Following the analysis of~\cite{WE23}, we further introduce ratios between coherent and incoherent signals. The first is
\begin{equation}\label{eq:ratio_L}
    L(z,\tau) \equiv \frac{|\rho_{eg}(z, \tau)|^2}{\rho_{ee}(z, \tau)} \, ,
\end{equation}
which is relevant for thin targets in the absence of propagation effects. The second is
\begin{equation}\label{eq:ratio_S}
    S(z,\tau) \equiv \frac{|\Omega(z, \tau)|^2}{\rho_{ee}(z, \tau)} \, ,
\end{equation}
its generalization accounting for propagation, which we evaluate at the medium's exit $z=d$. However, $S$ only captures the incoherent emission from a single position within the target. We therefore also consider
\begin{equation}\label{eq:ratio_D}
    D(z,\tau) \equiv \frac{|\Omega(z, \tau)|^2}{\sum \rho_{ee}(z, \tau)} \, ,
\end{equation}
in which the denominator accounts for the total incoherently scattered light integrated over the full target thickness, thus providing a more complete characterization of the entire medium.

As an example, we show the results for the time-dependent propagated field $\Omega(d, \tau)$ and the nuclear coherence $\rho_{eg}(d,t)$ at the medium's exit $z=d$ in Fig.~\ref{fig:benchmark}, for a target with thickness $d = 5\,\mu\mathrm{m}$. The linear scale in the left panel (a) illustrates the short-time decay, whereas the logarithmic presentation in (b) highlights the experimentally accessible  dynamics on longer time scales. The  pulse area of $\mathcal{A} = 0.01\pi$ ensures that we remain in the low-excitation regime, and the figure also shows the corresponding analytical solutions in Eqs.~(\ref{responsefunction}, \ref{rhoegana}) for reference. For the numerical calculations, the prompt pulse is modeled as a short Gaussian of approximately $25\,\mathrm{fs}$ duration. We numerically checked that the results presented here do not depend on the precise value as long as it is sufficiently short.

\begin{figure}
    \centering
    \includegraphics[width=\columnwidth]{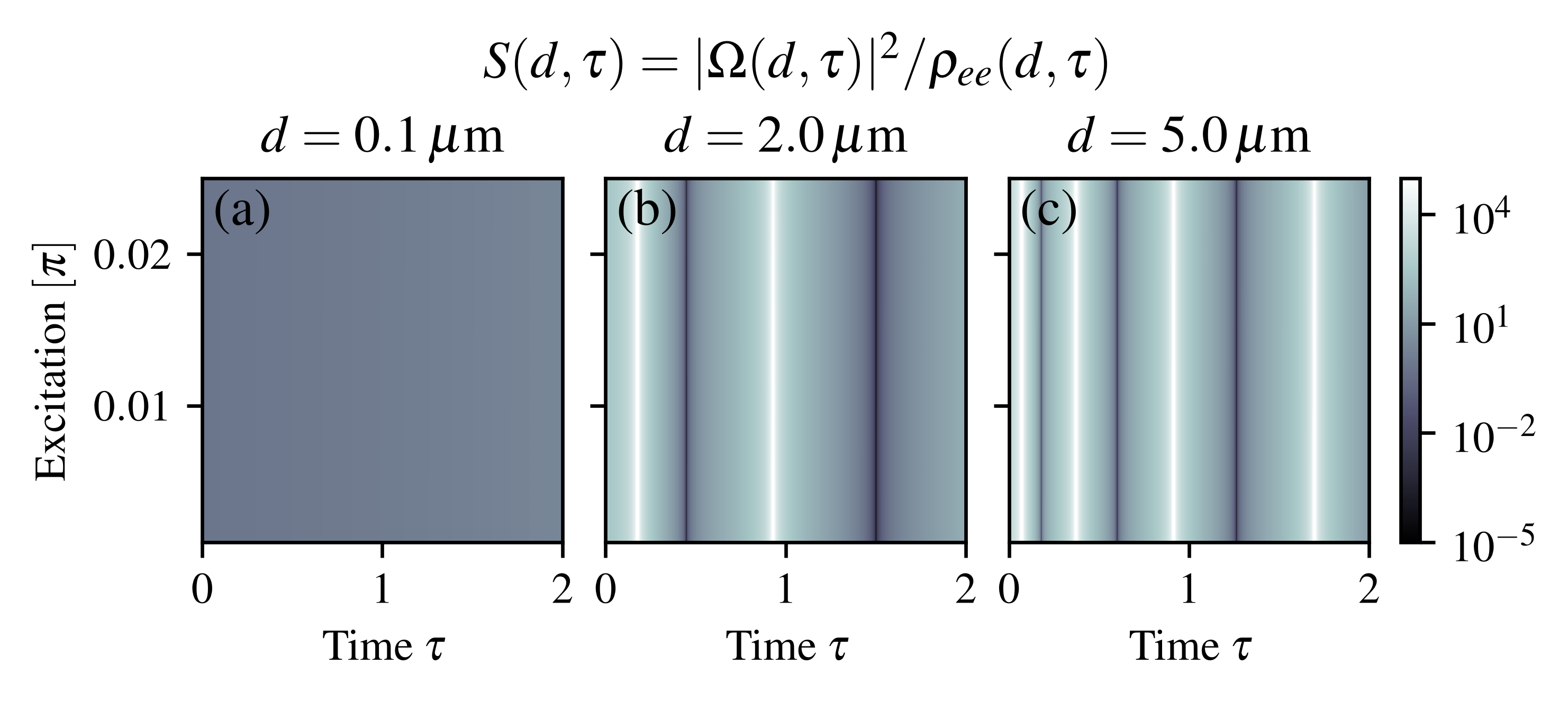}
    \caption{Ratio $S(d,\tau) = |\Omega(d, \tau)|^2/\rho_{ee}(d, \tau)$ between the coherent forward scattering intensity and the incoherently scattered intensity at the target's exit, in the low-excitation regime (LER). Results are shown on a logarithmic scale for sample thicknesses (a) $0.1\,\mu\mathrm{m}$, (b) $2\,\mu\mathrm{m}$, and (c) $5\,\mu\mathrm{m}$ (left to right). }
    \label{fig:ratio_S_2D}
\end{figure}
\begin{figure}
    \centering
    \includegraphics[width=\columnwidth]{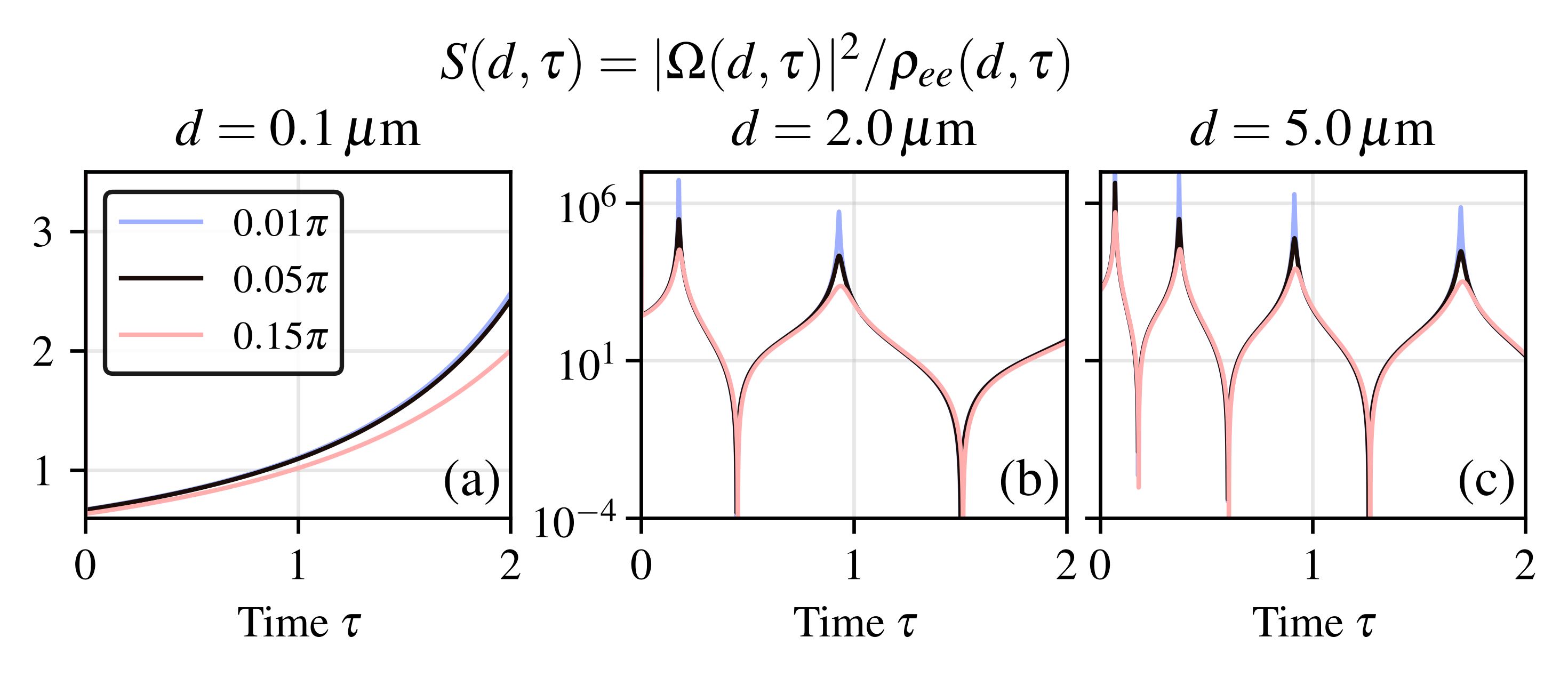}
    \caption{Ratio $S(d,\tau) = |\Omega(d, \tau)|^2/\rho_{ee}(d, \tau)$ at different excitation conditions. The three panels show results on a logarithmic scale for sample thicknesses (a) $0.1\,\mu\mathrm{m}$, (b) $2\,\mu\mathrm{m}$, and (c) $5\,\mu\mathrm{m}$. The three curves compare the LER ($\mathcal{A} = 0.01~\pi$, a section through Fig.~\ref{fig:ratio_S_2D}) with two excitation conditions slightly beyond the LER ($\mathcal{A} = 0.05~\pi$, $\mathcal{A} = 0.15~\pi$).}
    \label{fig:ratio_S_2D_lineout}
\end{figure}

\section{Propagation effects at the onset of excitation beyond the linear regime}\label{section:propeffectsLER}

In the limit of a thin target $b\tau \ll 1$ without propagation effects, Ref.~\cite{WE23} proposed the ratio $L(d,\tau)$ between the coherently and incoherently emitted signal as an experimentally accessible signature for excitation beyond the linear regime. They found that for thin targets, the ratio remains constant within the LER,  i.e., $L(\tau) = L_0 = \mathrm{constant}$. By contrast, it becomes time-dependent already in  leading order of  excitation beyond the LER, $L(\tau) \neq \mathrm{constant}$. In the following, we generalize these results to the case of NFS in thicker targets, including the  propagation effects.

Results for the ratio $L(d, \tau)$ are shown in Fig.~\ref{fig:ratio_L_2D}. The  panels compare three $\alpha$-Fe targets of different  thicknesses -- (a) $0.1\,\mu\mathrm{m}$, (b) $2\,\mu\mathrm{m}$, and (c) $5\,\mu\mathrm{m}$. In each panel, the  ratio is shown encoded in the color scale, as function of time $\tau$ and pulse area $\mathcal A$. 

For thin targets (left panel (a)), we recover the results of  Ref.~\cite{WE23}: The ratio $L(d, \tau)$ remains constant at low excitation. This is shown more clearly in Fig.~\ref{fig:ratio_L_2D_lineout}, which depicts time-dependent ratios as function of time for three different levels of excitation. The lowest degree of excitation ($0.01~\pi$) is a section through  Fig.~\ref{fig:ratio_L_2D}. In this case, for the thin target in the left panel (a), the ratio remains constant. By contrast, the two other curves in (a)   depict stronger excitation ($0.05~\pi, 0.15~\pi$), leading to a time-dependent ratio, thereby recovering the results of~\cite{WE23}.

\begin{figure}
    \centering
    \includegraphics[width=\columnwidth]{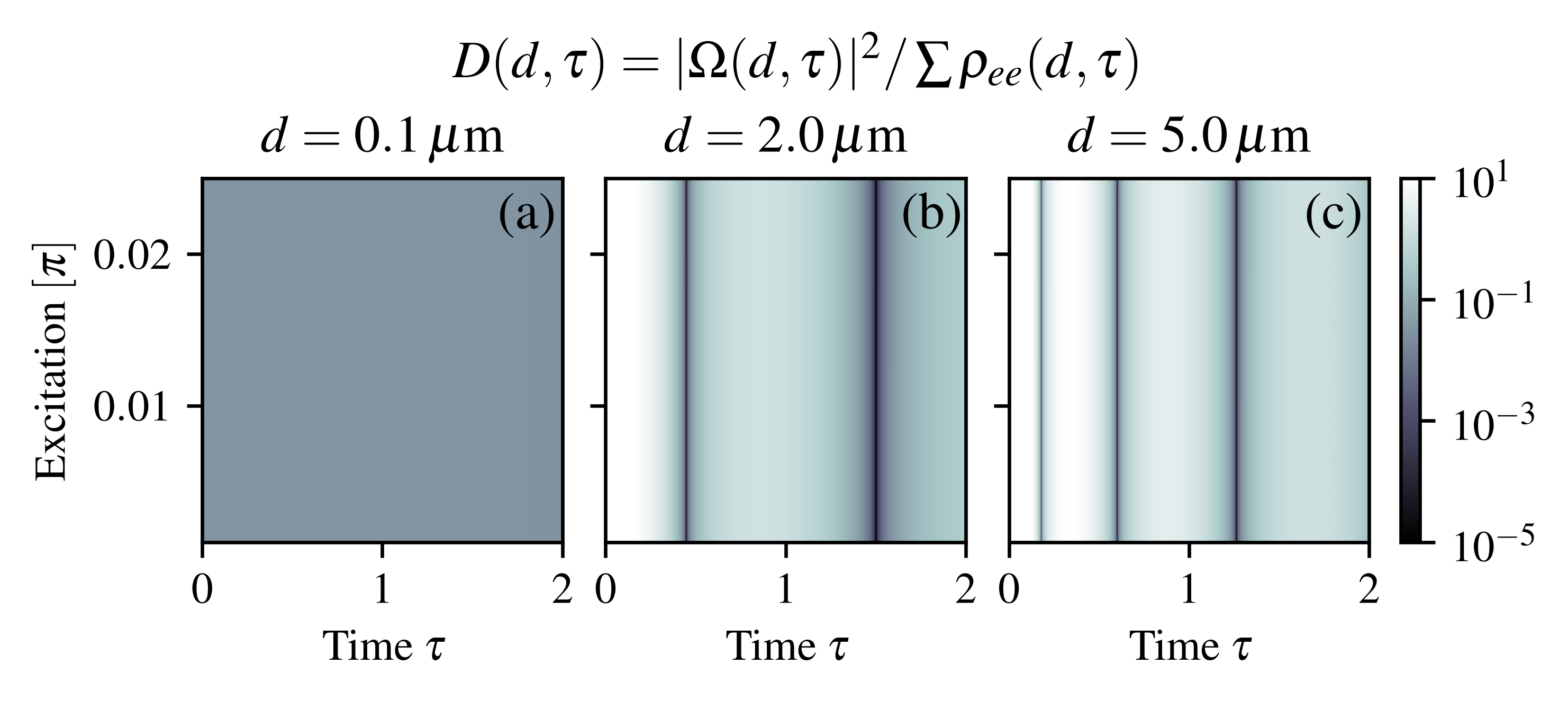}
    \caption{Ratio $D(d,\tau) = |\Omega(d, \tau)|^2/ \sum\rho_{ee}(d, \tau)$ between the coherent forward scattering intensity and the total incoherently scattered intensity at the target's exit, in the low-excitation regime (LER). Results are shown on a logarithmic scale for sample thicknesses (a) $0.1\,\mu\mathrm{m}$, (b) $2\,\mu\mathrm{m}$, and (c) $5\,\mu\mathrm{m}$ (left to right). }
    \label{fig:ratio_D_2D}
\end{figure}
\begin{figure}
    \centering
    \includegraphics[width=\columnwidth]{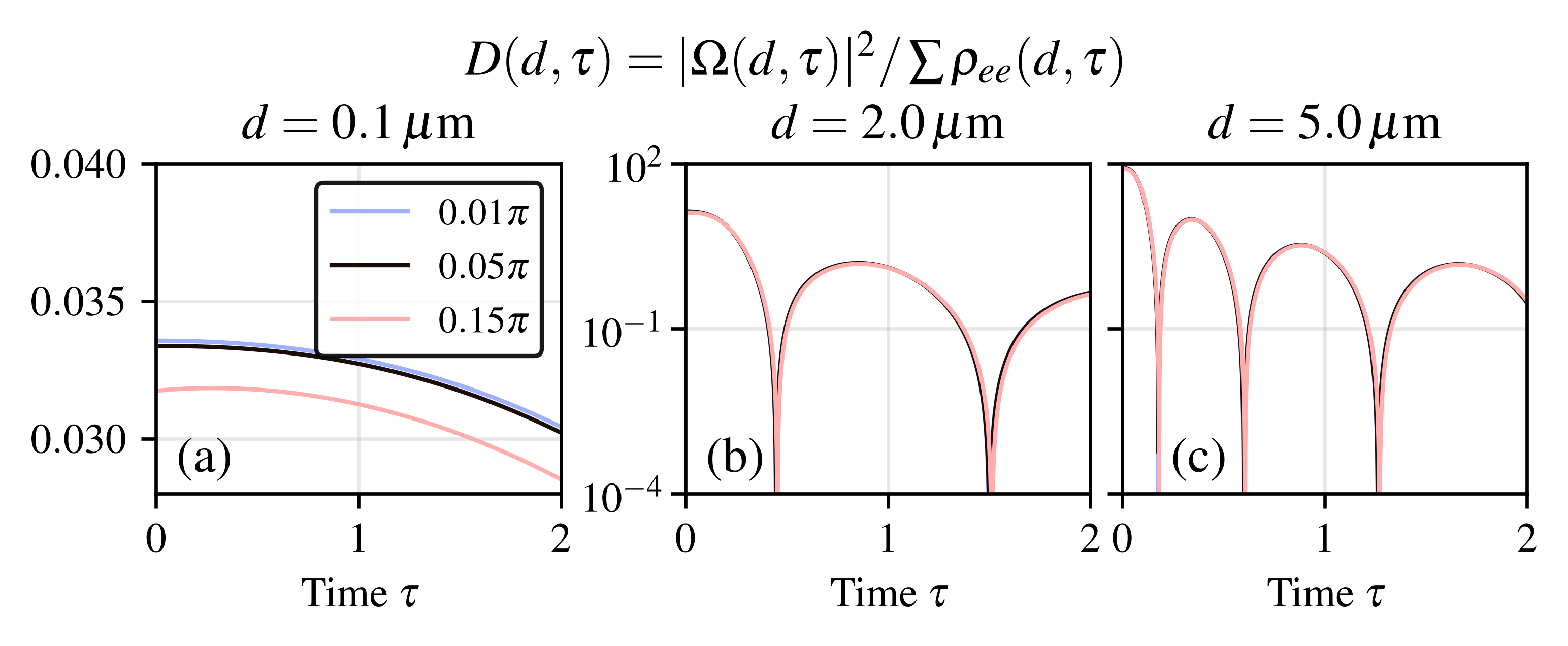}
    \caption{Ratio $D(d,\tau) = |\Omega(d, \tau)|^2/\sum\rho_{ee}(d, \tau)$ at different excitation conditions. The three panels show results on a logarithmic scale for sample thicknesses (a) $0.1\,\mu\mathrm{m}$, (b) $2\,\mu\mathrm{m}$, and (c) $5\,\mu\mathrm{m}$. The three curves compare the LER ($\mathcal{A} = 0.01~\pi$, a section through Fig.~\ref{fig:ratio_D_2D}) with two excitation conditions slightly beyond the LER ($\mathcal{A} = 0.05~\pi$, $\mathcal{A} = 0.15~\pi$). For the larger thicknesses in panels (b) and (c), all three curves are nearly indistinguishable, while panel (a) shows visible deviations between the LER ($\mathcal{A} = 0.01~\pi$) and slightly beyond ($\mathcal{A} = [0.05, 0.15]~\pi$).} 
    \label{fig:ratio_D_2D_lineout}
\end{figure}

Next, we generalize this analysis to thicker targets. The middle panel (b) of Fig.~\ref{fig:ratio_L_2D} shows that the propagation effects lead to a qualitative change as compared to the  thin target results: The ratio $L(d, \tau)$ is no longer constant in time, even at low excitation. The corresponding results in Fig.~\ref{fig:ratio_L_2D_lineout}(b) clearly show the presence of Bessel-beats, as expected.  Nevertheless, outside the temporal regions affected by the Bessel beats, the ratio remains a signature for excitation beyond the LER.  At low excitation ($0.01~\pi$), $L(d, \tau)$ remains constant outside the temporal regions affected by Bessel beats. By contrast, at higher excitation,  the corresponding ratios outside the Bessel beat regions change with time, similar to the case without propagation effects. Analogous results are observed for even thicker targets in panels (c) of Figs.~\ref{fig:ratio_L_2D} and \ref{fig:ratio_L_2D_lineout}. Note, however, that towards thicker targets, this  signature is obscured by a progressive broadening of the Bessel beats in time, a propagation effect which will be investigated in more detail in Sec.~\ref{section:timeevolution_rhoee}.

We now turn to  the ratio $S(\tau) = |\Omega(d, \tau)|^2/\rho_{ee}(d, \tau)$, which relates the propagated coherently-scatted field  to the incoherently scattered intensity at the target's exit. This ratio relates better to experimentally accessible signatures for thicker targets with propagation effects, and generalizes the ratio $L$ introduced in \cite{WE23} in the absence of propagation effects. Results are shown in Fig.~\ref{fig:ratio_S_2D} as function of time and degree of excitation. Corresponding results at three fixed selected pulse areas are shown in Fig.~\ref{fig:ratio_S_2D_lineout}.

We find that the ratios $S(\tau)$ and $L(\tau)$ differ substantially. Unlike for $L(\tau)$ in  panel (a) of Fig.~\ref{fig:ratio_S_2D}, the corresponding section for $S(\tau)$ in the left panel (a) of Fig.~\ref{fig:ratio_S_2D_lineout} shows  that the ratio $S(\tau)$ has a pronounced time-dependence  even at low excitation and in the thin-target limit. Nevertheless, the ratio $S(\tau)$ is still found to depend on the degree of excitation, as can be seen from the curve for $\mathcal{A}=0.15~\pi$. 

Generalizing to thicker targets with propagation effects (center panels (b) in Figs.~\ref{fig:ratio_S_2D},~\ref{fig:ratio_S_2D_lineout}), another qualitative difference to the ratio $L(\tau)$ is observed: While $L(\tau)$ only exhibits minima due to the dynamical beat structure in the coherently scattered signal in the numerator, the ratio $S(\tau)$ also features maxima due to Bessel-function minima in the incoherently scattered light in the denominator. These maxima of the ratio have a strong dependence on the degree of excitation for thicker targets. Analogous results are qualitatively recovered also for the thickest considered target (right panels in Figs.~\ref{fig:ratio_S_2D},\ref{fig:ratio_S_2D_lineout}).

We further observe a broadening of the maxima in $S(\tau)$ with increasing target thickness. In particular, for the thicker targets ($2\,\mu\mathrm{m}$ and $5\,\mu\mathrm{m}$), the maxima in $S(\tau)$ for $\mathcal{A} = 0.05\pi, 0.15\pi$ are significantly less pronounced than those for $\mathcal{A} = 0.01\pi$. This can be attributed to propagation effects on $\rho_{ee}$ leading to a broadening of the Bessel-function minima, which will be discussed in more detail in Sec.~\ref{section:popinv_beyond} below.

Although the ratio $S(\tau)$ is easier to measure experimentally than $L(\tau)$, since it considers the forward-scattered light rather than the nuclear coherence, it only captures the incoherent emission at a single position within the target, rather than the total incoherent emission from the full medium, as illustrated in Fig.~\ref{fig:overview_bild}. Therefore, we next consider the ratio $D(\tau)$, defined in Eq.~\ref{eq:ratio_D}, which relates the coherently scattered light to the total incoherently scattered light integrated over the target.

Results for $D(d, \tau)$ are shown in Fig.~\ref{fig:ratio_D_2D} for three $\alpha$-Fe targets of different thicknesses: (a) $0.1\,\mu\mathrm{m}$, (b) $2\,\mu\mathrm{m}$, and (c) $5\,\mu\mathrm{m}$. In each panel, the ratio is shown as a function of time $\tau$ and pulse area $\mathcal{A}$, encoded in the color scale. In the thin-target panel (a), no clear time dependence is visible in the 2D plot; however, the lineout in Fig.~\ref{fig:ratio_D_2D_lineout}(a) reveals that $D(\tau)$ is not constant in time even at low excitation. Notably, in contrast to $S(\tau)$, which increases monotonically in time, $D(\tau)$ decreases monotonically.

For the thicker targets in panels (b) and (c), the Bessel beats familiar from the propagated field reappear. However, in contrast to $S(\tau)$, the peaks are no longer visible in $D(\tau)$. This is a consequence of the summation over incoherent contributions from different depths within the target, which will be discussed in more detail in Sec.~\ref{section:timeevolution_rhoee}.

In summary, we have shown that the results of \cite{WE23} are fully recovered in the low-excitation regime for thin targets, where propagation effects can be neglected. In particular, our results confirm the role of the ratio $L(\tau)$ as a signature for excitation beyond the LER: it remains constant within the LER, but acquires a time-dependence at higher excitation. We generalized these results to thicker targets with propagation effects, where the ratio exhibits strong dynamical Bessel-type beats. We further introduced the ratio $S(\tau)$ between the propagated coherently-scattered light intensity and the incoherently scattered intensity at the target exit, which is the more readily accessible quantity in standard NFS experiments. We found that this ratio is more sensitive to propagation effects: even at low target thickness it acquires a time-dependence, which still encodes the degree of excitation. For thicker targets, propagation effects give rise to pronounced Bessel-type beating in both the coherently and incoherently scattered components, such that $S(\tau)$ assumes pronounced minima and maxima whose positions and amplitudes depend on the degree of excitation, however in a less clear fashion than for thinner targets. Finally, we introduced the ratio $D(\tau)$, which replaces the local incoherent signal in the denominator with the total incoherent emission integrated over the full target. While $D(\tau)$ shares the Bessel-beat structure of $S(\tau)$ for thicker targets, the integration over the target depth washes out the peaks, resulting in a monotonically decreasing ratio whose time-dependence is less sensitive to the degree of excitation.

\section{Propagation effects at intermediate excitation} \label{section:farbeyondLER}

\subsection{Observable ratios $S$ and $D$}

Having established the behavior of the ratios in and slightly beyond the LER, we now turn to the strongly excited regime. Since the ratio $L(\tau)$ does not account for propagation effects, it is not a suitable observable for the thicker targets considered here, and we focus on $S(\tau)$ and $D(\tau)$.

\begin{figure}
    \centering
    \includegraphics[width=\columnwidth]{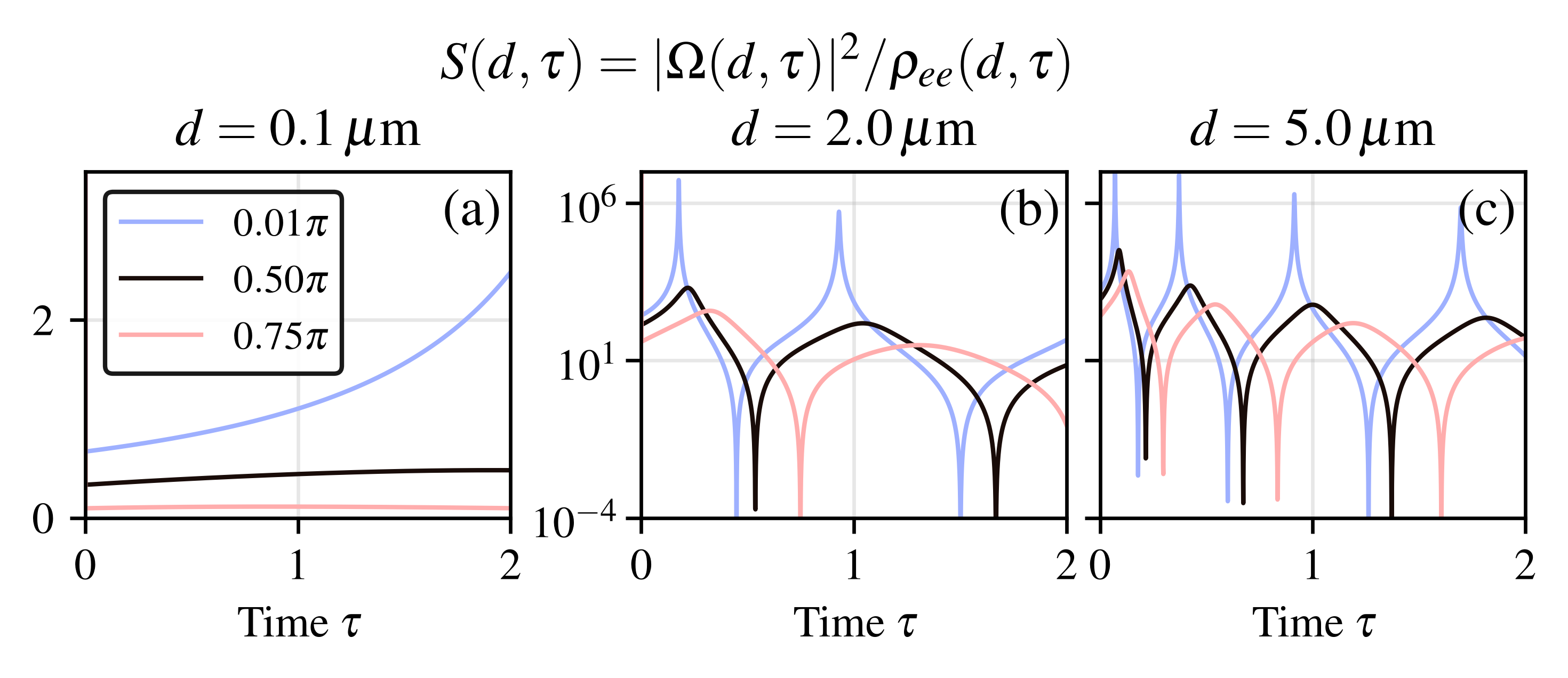}
    \caption{Ratio $S(d,\tau) = |\Omega(d,\tau)|^2/\rho_{ee}(d,\tau)$ at intermediate excitation conditions. The three panels show results on a logarithmic scale 
    for sample thicknesses (a) $0.1\,\mu\mathrm{m}$, (b) $2\,\mu\mathrm{m}$, 
    and (c) $5\,\mu\mathrm{m}$. The three curves compare the LER reference 
    ($\mathcal{A} = 0.01\,\pi$) with $\mathcal{A} = 0.50\,\pi$ and $\mathcal{A} = 0.75\,\pi$. Towards higher excitation, the intensity maxima in thicker targets are progressively washed out.  For thicker targets in panels (b) and (c), the Bessel-beat minima shift in time with     increasing excitation strength.}
    \label{fig:ratio_S_lineouts_higherexc}
\end{figure}

\begin{figure}
    \centering
    \includegraphics[width=\columnwidth]{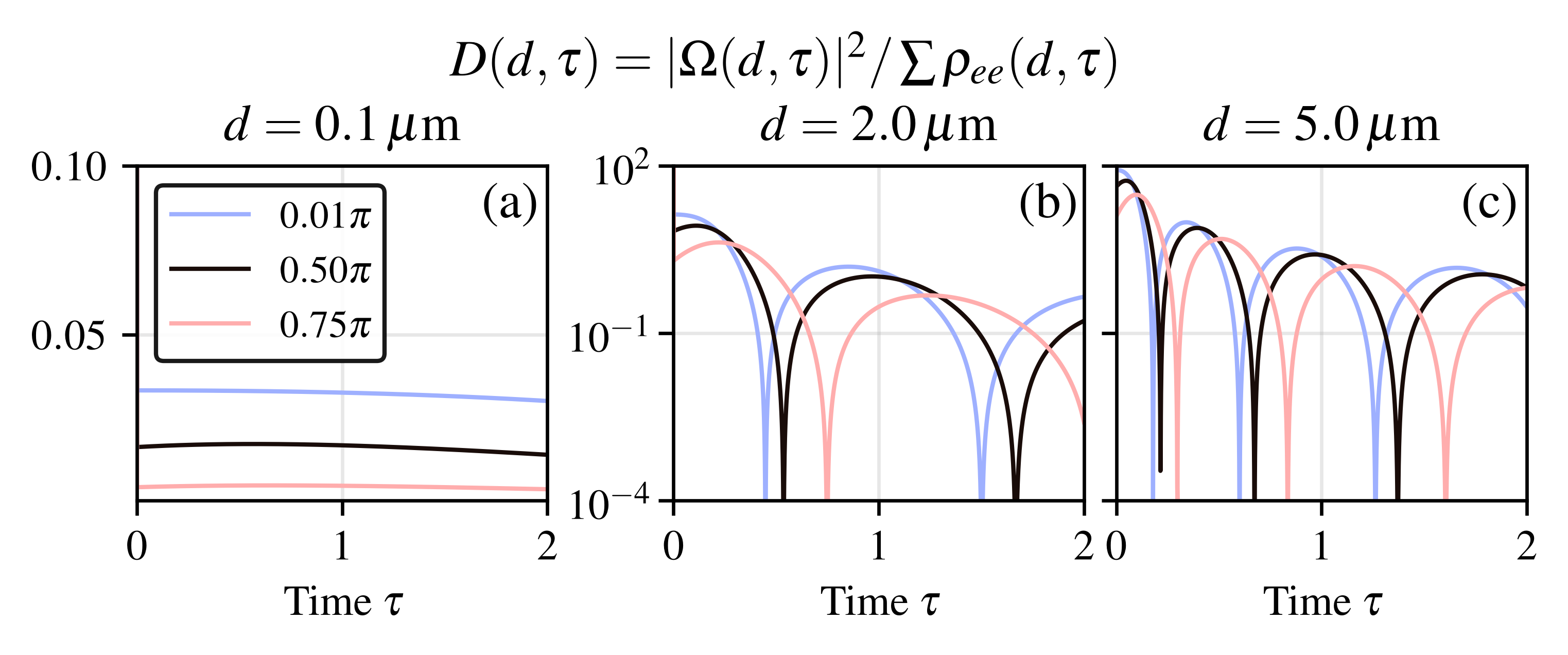}
    \caption{Ratio $D(d,\tau) = |\Omega(d,\tau)|^2/\sum\rho_{ee}(d,\tau)$ 
    at intermediate excitation conditions, for the same parameters as 
    Fig.~\ref{fig:ratio_S_lineouts_higherexc}. As in $S(\tau)$, the positions 
    of the Bessel-beat minima shift with excitation strength, providing a 
    sensitive  signature for the degree of excitation discussed in 
    Sec.~\ref{section_nonlinearsignature}.}
    \label{fig:ratio_D_lineouts_higherexc}
\end{figure}

Results for $S(d,\tau)$ and $D(d,\tau)$ at strong excitation are shown in Figs.~\ref{fig:ratio_S_lineouts_higherexc} and 
\ref{fig:ratio_D_lineouts_higherexc}, respectively, as lineouts for the same three target thicknesses as before. For the thin target in panel (a), both ratios show a smooth time-dependence with a clear ordering by excitation strength, consistent with the behavior found in the previous section.

For thicker targets in panels (b) and (c), the most striking feature at strong excitation is a shift in the positions of the Bessel-beat minima compared to the LER reference. These time shifts constitute a sensitive signature of nonlinear excitation and will be analyzed in detail in Sec.~\ref{section_nonlinearsignature}.

A further notable difference between the two ratios emerges at high excitation: whereas $S(\tau)$ and $D(\tau)$ differ significantly at low excitation due to the pronounced spikes in $\rho_{ee}$, these spikes are washed out at strong excitation, causing the two ratios to converge toward similar behavior. This washing out of the incoherent emission structure reflects the saturation of the nuclear transition at high pulse areas.

Motivated by these observations, we proceed by studying the dynamics of $\rho_{ee}$ in the target.

\subsection{Time evolution of $\rho_{ee}$ }
\label{section:timeevolution_rhoee}

\begin{figure}
    \centering
    \includegraphics[width=\columnwidth]{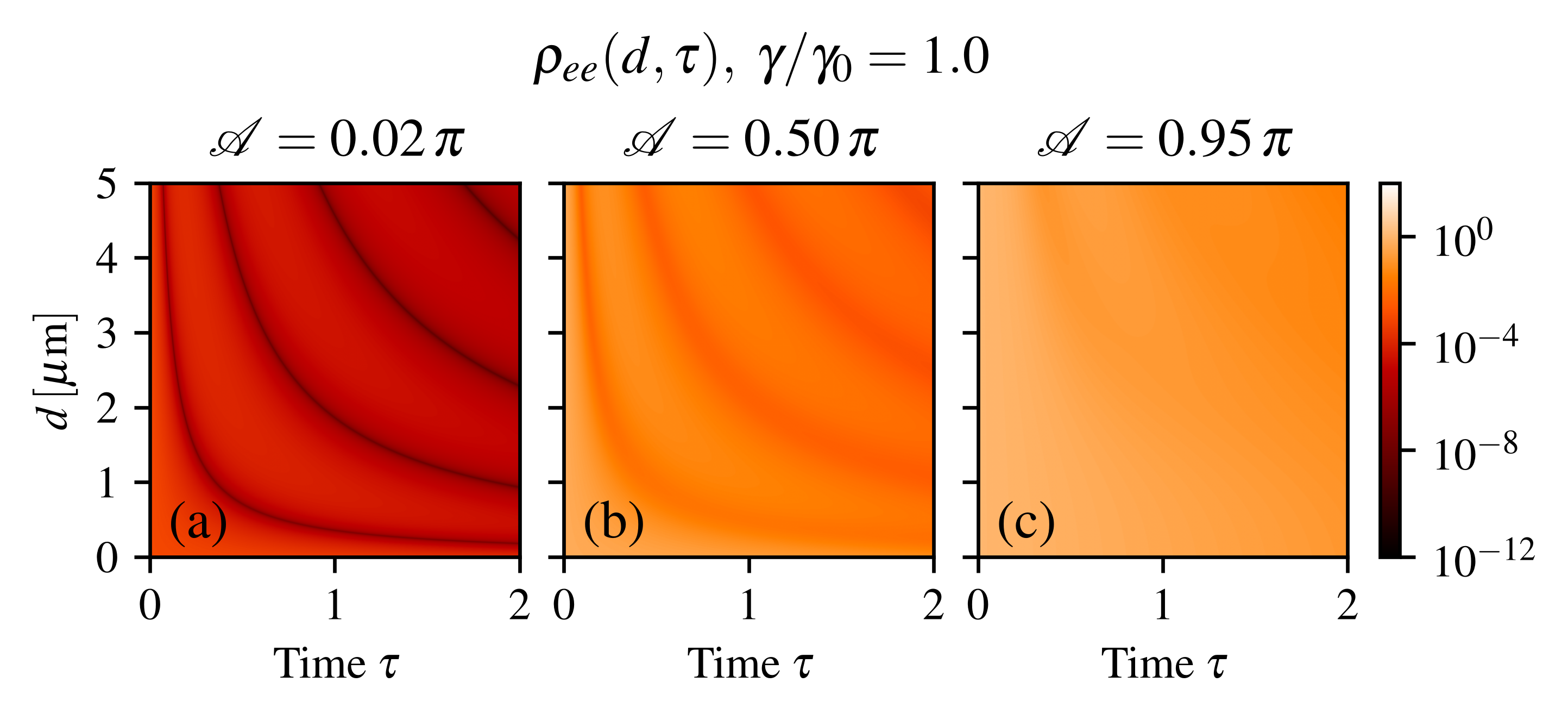}
    \caption{Population in the excited state $\rho_{ee}$ plotted as a function of position and time for three degrees of excitation, $\mathcal{A} = (0.02,\,0.5,\,0.95)\pi$ (left to right). The decay rate is $\gamma = \gamma_0$. The color bar indicates the value of $\rho_{ee}$ on a logarithmic scale.  In the LER, Bessel-type dynamics are visible due to the coupling to $\rho_{eg}$, but  these modulations gradually wash out at higher excitation, where spontaneous decay becomes increasingly dominant.}
    \label{fig:in_target_rhoee}
\end{figure}

\begin{figure}
    \centering
    \includegraphics[width=\columnwidth]{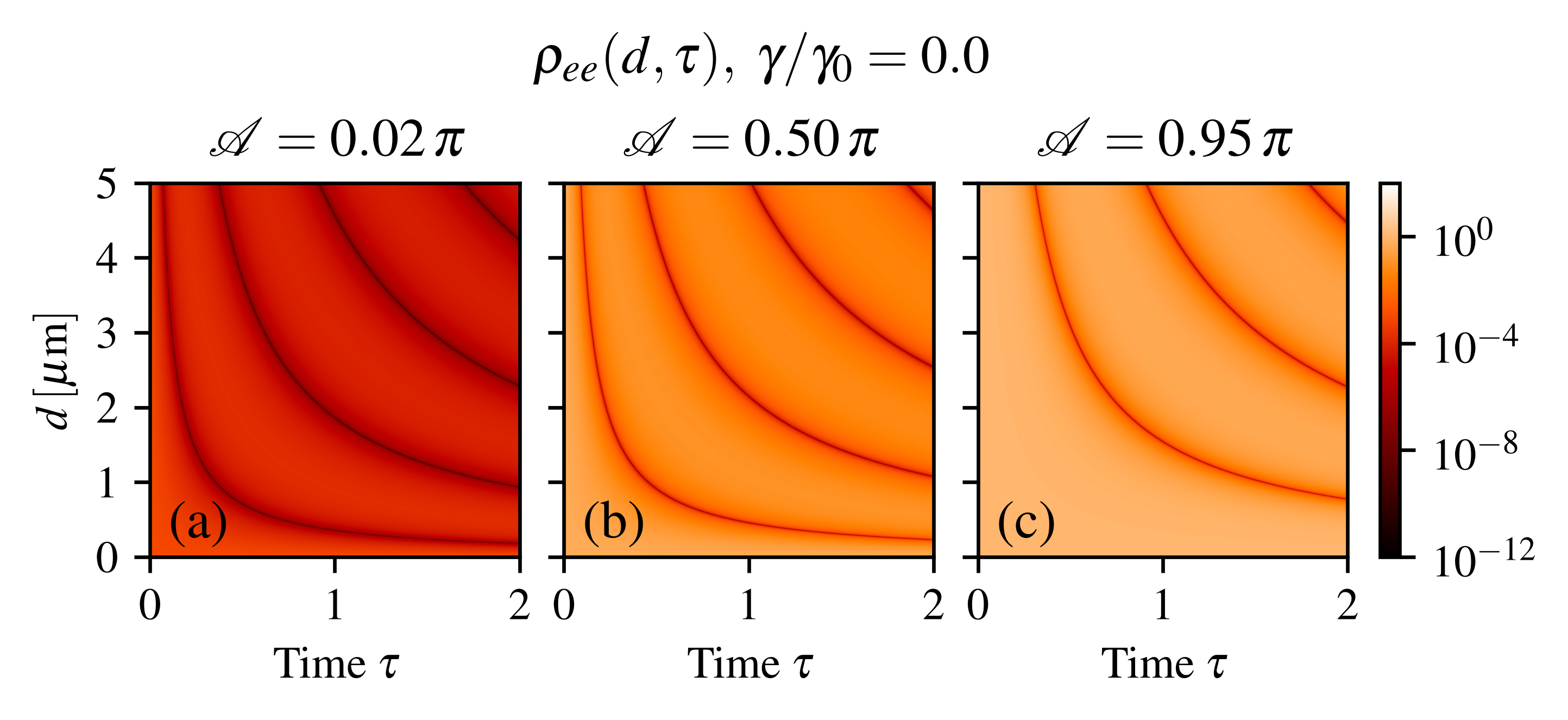}
    \caption{Same as Fig.~\ref{fig:in_target_rhoee}, but with a strongly suppressed 
    decay rate, $\gamma = 0$. Unlike in Fig.~\ref{fig:in_target_rhoee}, the 
    Bessel-type dynamics now persist even at high excitation, confirming that the 
    washing-out of these features is driven by spontaneous decay rather than 
    excitation strength alone.}
    \label{fig:in_target_rhoee_gamma0}
\end{figure}

We start by investigating the excited-state dynamics \( \rho_{ee} \)  inside the target. Figure~\ref{fig:in_target_rhoee} shows \( \rho_{ee}(\tau) \) in the exit slice after a propagation through a target of length $d$. Results are compared for three different pulse areas: (a) in the LER ($\mathcal{A}=0.02\pi$), (b) substantial excitation ($\mathcal{A}=0.5\pi$), and (c) close to inversion ($\mathcal{A}=0.95\pi$). 

In the low-excitation regime (a), distinct minima are visible, which arise from propagation effects leading to the Bessel function minima. With increasing propagation distance, the minima shift towards shorter times after excitation, as expected. 

At higher excitation (b,c), the minima still persist, but their visibility is reduced such that they appear less pronounced. This washing-out of the Bessel minima can be understood by noting that they arise from the destructive interference of contributions from different multiple-scattering orders. The nuclear coherences of the upstream parts of the target act as source terms of these scattering contributions. Their optical Bloch equations include contributions from the excited state population. At low excitation, these contributions can be neglected. But towards higher excitation, the population dynamics becomes relevant, and leads to a dephasing of the coherences, reminiscent of the transition from Rabi oscillations to  a stationary state. In order to cross-check the interpretation of the loss of visibility in the Bessel beats of the excited state population in terms  of the decay rate, we repeat  the calculation with decay rate set to $\gamma = 0$. The results are shown in Fig.~\ref{fig:in_target_rhoee_gamma0}. As expected, we find that the Bessel-type structures persist with high visibility even at higher excitations in the absence of spontaneous decay. 

Note that this reduction in the Bessel-beat contrast at higher excitation explains why the ratio $S(d,\tau)$ in Fig.~\ref{fig:ratio_S_2D} exhibited a reduction in peak intensity with increasing degree of excitation. The maxima in $S(d,\tau)$ arise from the minima in $\rho_{ee}$, and therefore are reduced with decreasing contrast of the Bessel minima in $\rho_{ee}$.

\begin{figure}[t!]
    \centering
    \includegraphics[width=\columnwidth]{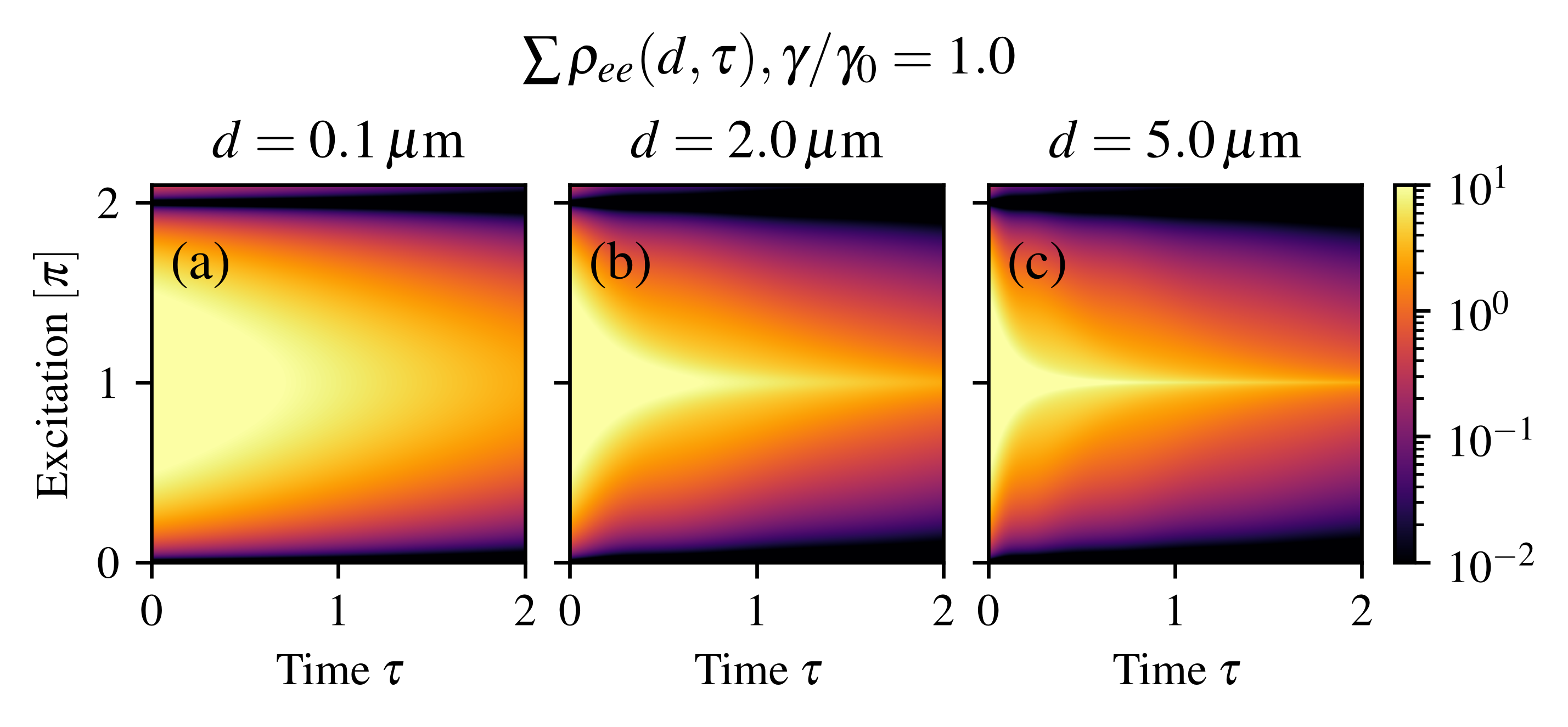}
    \caption{The total excited-state population $\Sigma\rho_{ee}(d,\tau)$ as a function of degree of excitation and time, for three thicknesses, $0.1\,\mu\mathrm{m}$, $2\,\mu\mathrm{m}$, and 
    $5\,\mu\mathrm{m}$ (left to right, $\alpha$-Fe). The color bar indicates the value of 
    $\Sigma\rho_{ee}$ on a logarithmic scale.  Unlike the single-slice signal (Fig.~\ref{fig:in_target_rhoee}), the Bessel-like dynamics are washed out, since the sum in the total excited-state population ranges over thickness-dependent Bessel minima occurring at different times.}
    \label{fig:sum_rhoee_LER}
\end{figure}

\section{Propagation effects around population inversion and beyond}\label{section:popinv_beyond}

After having discussed the model and observables in the LER regime and at the onset of nonlinear excitation, we now discuss stronger degrees of excitation, around  population inversion and beyond.

\subsection{Total incoherent radiation $\Sigma\rho_{ee}(d,\tau)$}

The observables $L(d,\tau)$ and $S(d,\tau)$ defined in Sec.~\ref{section:observables} both contain contributions from the incoherently scattered light emitted by the final thin slice of the target. These definitions were motivated by the desire to generalize results obtained in the thin-target limit~\cite{WE23} to thicker targets with propagation effects. Although their measurement is in principle possible experimentally (see Fig.~\ref{fig:overview_bild}), a more readily accessible  quantity is the  total incoherently scattered radiation $\Sigma\rho_{ee}(d,\tau)$ emitted by the entire target. 
This quantity can  equivalently be interpreted as $\rho_{ee}$ integrated over the spatial coordinate, corresponding, e.g., to the vertical axis in Fig.~\ref{fig:in_target_rhoee}.

This motivates the study of $\Sigma\rho_{ee}(d,\tau)$, and Fig.~\ref{fig:sum_rhoee_LER} shows it for three target thicknesses, 
$d \in \{0.1,\, 2.0,\, 5.0\}\,\mu\mathrm{m}$, over an excitation range of 
$\mathcal{A} \in [0, 2.1]\,\pi$. 
In the LER, the incident pulse excites only a small fraction of the nuclei, so the 
excited-state population remains low and the corresponding $\rho_{ee}$ signal is weak. 
As the pulse area increases beyond the LER, more nuclei are driven into the excited 
state, and the overall intensity increases correspondingly. In all cases, the excitation 
is largest immediately after the incident pulse and subsequently decays. Thicker targets generally lead to faster initial decay as a result of the phase imprinted onto the nuclear coherences by the exciting light pulse. Once the rapidly-decaying eigenmodes have decayed, the observed intensity is dominated by the remaining slower-decaying modes. With increasing 
pulse area towards inversion, the population remains excited for a longer time. At inversion $\mathcal{A} = \pi$, all nuclei are excited, no initial coherence is created and the incoherently scattered light persists for the longest duration. Towards even higher excitation beyond inversion, this trend is reversed and the lifetime of the excited-state population drops again. 

\begin{figure}[t!]
    \centering
    \includegraphics[width=\columnwidth]{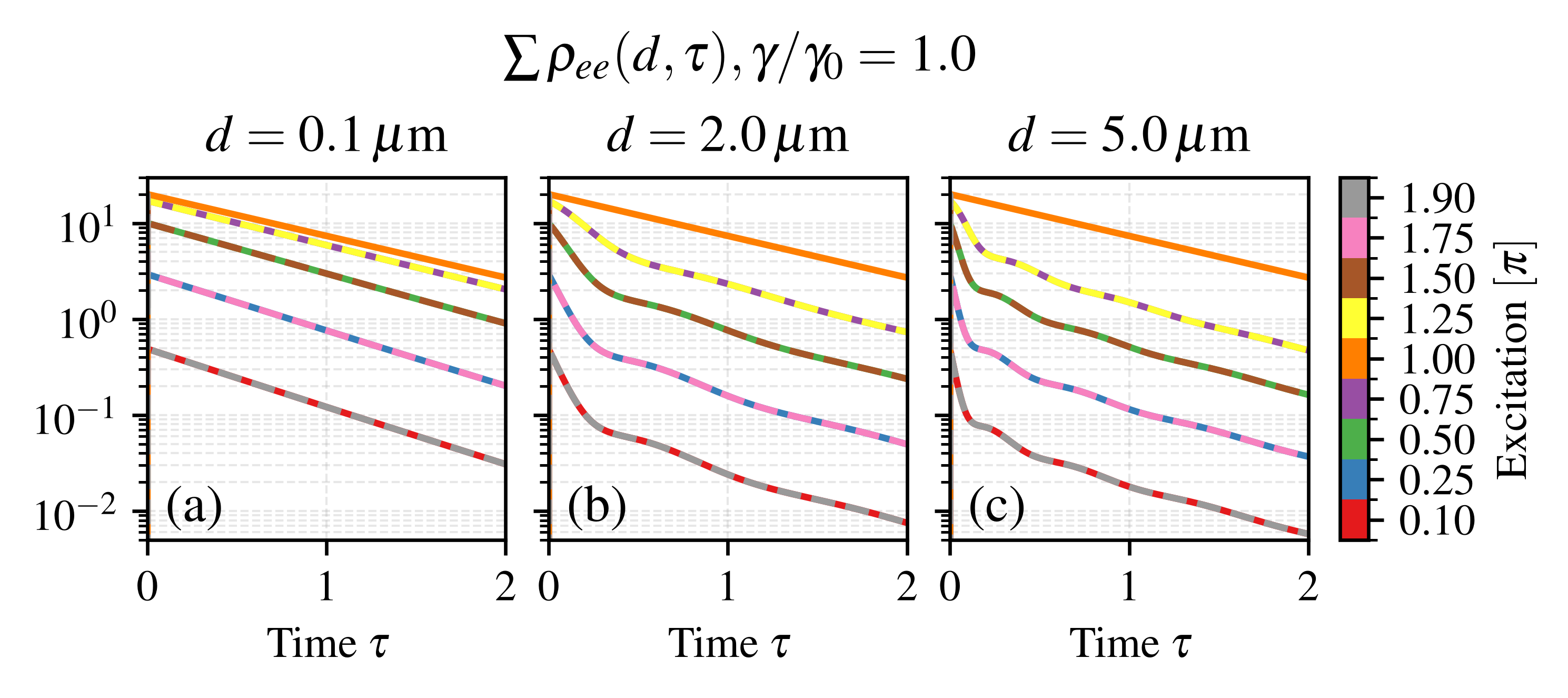}
    \caption{Slices through  $\Sigma\rho_{ee}(d,\tau)$ in Fig.~\ref{fig:sum_rhoee_LER} for different degrees of excitation. The color bar indicates the 
    excitation $\mathcal{A}$ (in units of $\pi$) on a linear scale. }
    \label{fig:sum_rhoee_lineouts}
\end{figure}

\begin{figure}[t!]
    \centering
    \includegraphics[width=\columnwidth]{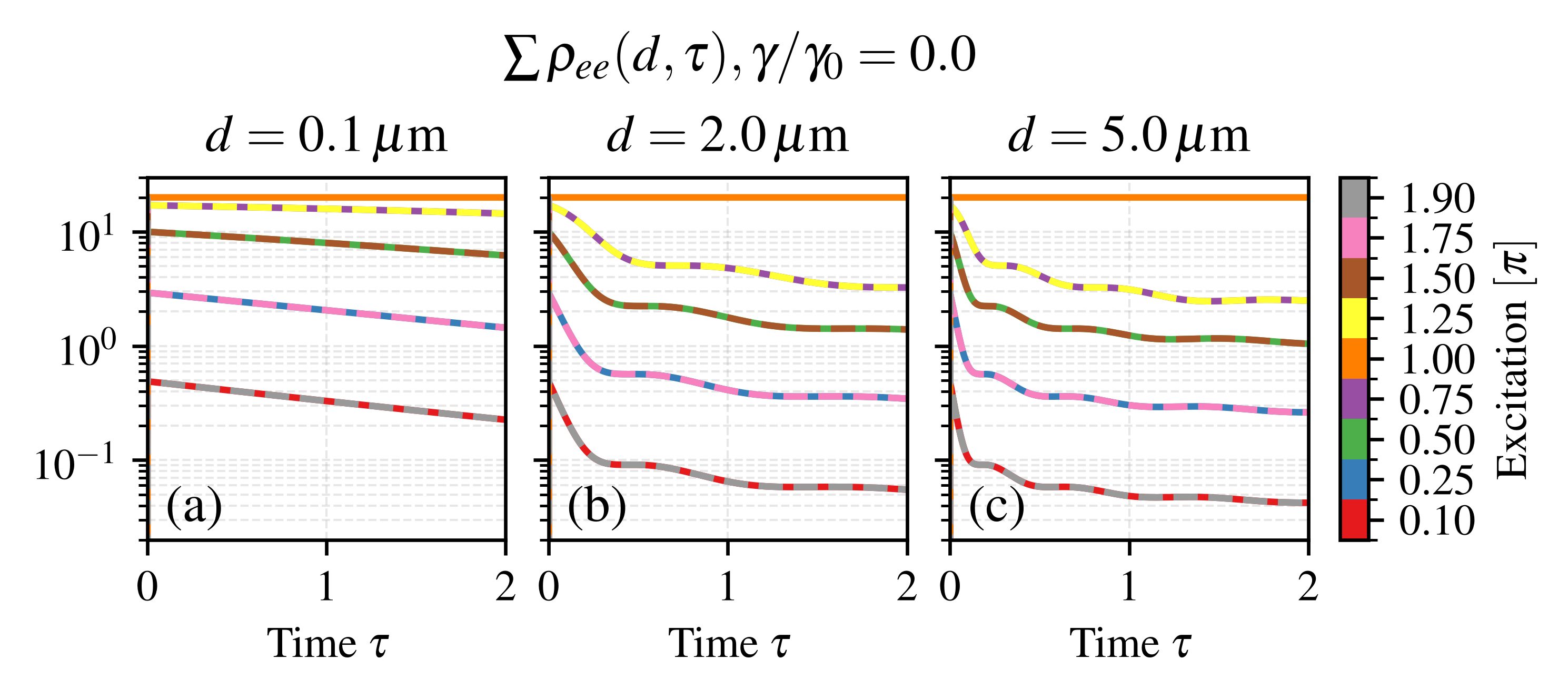}
    \caption{Same as Fig.~\ref{fig:sum_rhoee_lineouts}, but in the non-decaying limit, 
    $\gamma = 0$.}
    \label{fig:sum_rhoee_lineoutsgamma0}
\end{figure}

\begin{figure*}[t]
    \centering
    \includegraphics[width=0.75\textwidth]{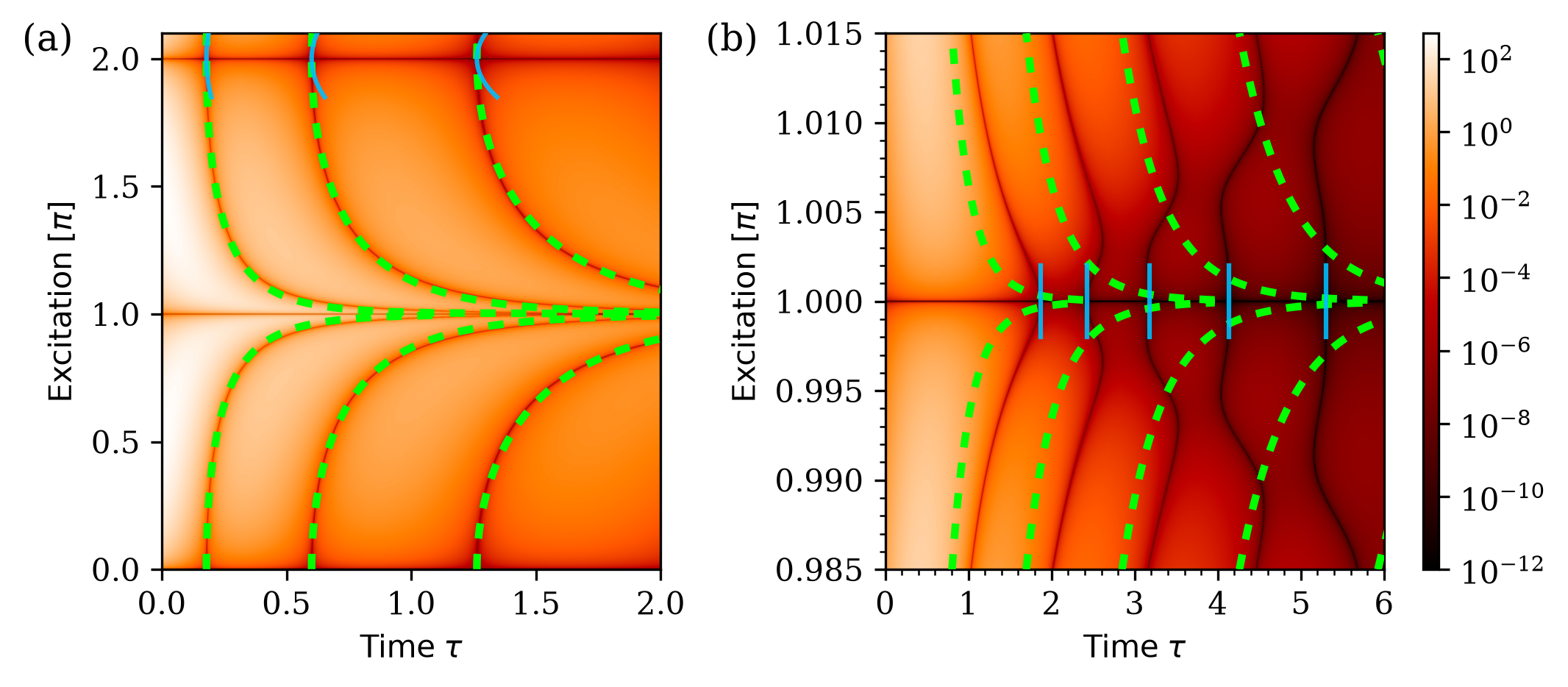}
    \caption{The coherent forward-scattering intensity $|\Omega(d,\tau)|^2$ as a function of time and degree of excitation. The target thickness is chosen as $5\,\mu\mathrm{m}$. (a) Overview of the excitation range $\mathcal{A}\in[0,2.1\pi]$ and time range $\tau\in[0,2]$. (b) Magnified view over an extended time range
    $\tau\in[0,6]$ around population inversion at $\mathcal{A}=\pi$. 
    In both panels, the green dotted lines indicate the positions of the dynamical
    beat minima predicted by the nonlinear pendulum model, Eq.~\eqref{eq:pendulum-beat-times}. The blue lines indicate corresponding  positions of minima predicted from the linearization-close-to-inversion model, Eq.~\eqref{eq:model-b-beat-times}. In (a), the position for $\mathcal{A}=2\pi$ is indicated, whereas in (b) the position at exact inversion $\mathcal{A}=\pi$ is shown. }
    \label{fig:transitions}
\end{figure*}

To study the relevant time scales in more detail, selected temporal lineouts from 
Fig.~\ref{fig:sum_rhoee_LER} are shown in Fig.~\ref{fig:sum_rhoee_lineouts} 
and Fig.~\ref{fig:sum_rhoee_lineoutsgamma0}, for the decaying case, $\gamma = \gamma_0$, 
and the non-decaying limit, $\gamma = 0$, respectively. In the thin-target limit 
(leftmost panel), the excited-state population undergoes simple exponential decay, as expected. However, already here a small dependence of the decay rate on the degree of excitation becomes visible. For thicker targets the decay deviates from exponential decay at later times (middle and right panels). The decay at initial times close to $t=0$ remains exponential, but with accelerated decay rate. This can be attributed to the relative phasing of all dipoles in the medium, which drives the emission dynamics. In other words, the most superradiant mode dominates the signal near $t=0$. Afterwards, for intermediate excitations, the population decay becomes inhomogeneous across the ensemble of dipoles due to propagation effects, and the residual excited fraction produces an oscillatory modulation 
of the decay rate at intermediate times. At late times, the decay becomes approximately exponential again, with rate approximately given by the natural decay rate.

By contrast, the inverted ensembles (pulse area $\pi$) or ensembles undergoing a full $2\pi$ excitation rotation due to the incident pulse, do not exhibit this more complex time dependence of the excitation dynamics. Rather, their dependence follows that of the LER. This can be understood by noting that according to the pulse-area 
theorem, Eqs.~\eqref{pulsearea_rhoee} and~\eqref{pulsearea_rhoeg}, these pulse areas 
leave no net dipole moment in the medium. Consequently, no collective dipole evolution is 
present, and the population decays purely exponentially, without acceleration or oscillatory structure.

\subsection{Coherent forward scattering}\label{section:transitions}

After having discussed the incoherent radiation emitted by the extended nuclear target, we now turn to the intensity of the x-rays coherently scattered in forward direction $|\Omega(d,\tau)|^2$, which is the main observable in most related experiments. Results are shown in Fig.~\ref{fig:transitions}, which depicts the intensity as function of time and degree of excitation for a target of thickness  $5\,\mu\mathrm{m}$.

We find that, starting from the LER, with increasing degree of excitation, the minima of the dynamical Bessel beats are progressively shifted to later times.  This shift becomes particularly pronounced around population inversion. The nonlinear pendulum model introduced in Sec.~\ref{sec:pendulum} captures this excitation-dependent shift, as indicated by the predicted minima shown as green dotted lines in Fig.~\ref{fig:transitions}(a). Note that this shift of the minima was also observed by Burnham and Chiao~\cite{BC69} for the case of vanishing decay rate $\gamma = 0$. 

Going beyond inversion, we find that the shift decreases again upon further excitation until $\mathcal{A}=2\pi$.  

To study the shift of the dynamical beat minima in more detail, Fig.~\ref{fig:transitions}(b)  shows a magnification of (a)  around  population inversion ($\mathcal{A}=\pi$), also including later times after excitation. We find that in the immediate vicinity of population inversion, the predictions of the nonlinear pendulum model increasingly deviate from the numerical results. This deviation can be traced back to the omission of the  spontaneous decay in this model, which becomes more and more relevant for the dynamics towards inversion. In particular, in the limit $\mathcal{A}\to \pi$, the pendulum model predicts an asymptotic shift of the intensity minimum to late times which is at odds with the full numerical simulation. 

By contrast, the model based on a linearization around inversion in Sec.~\ref{sec:linearized}, Eq.~\eqref{eq:model-b-beat-times}, accounts for spontaneous decay in the limit of small nuclear coherence, and predicts finite times for the dynamical beat minima in the limit $\mathcal{A}\to\pi$. The predicted times at inversion are indicated by the blue dashed lines in Fig.~\ref{fig:transitions}(b).  Note that the linearization model also correctly predicts the minima at $\mathcal{A}=2\pi$, as indicated by the corresponding blue dashed lines in Fig.~\ref{fig:transitions}(a).

\begin{figure}[t]
    \centering
    \includegraphics[width=\columnwidth]{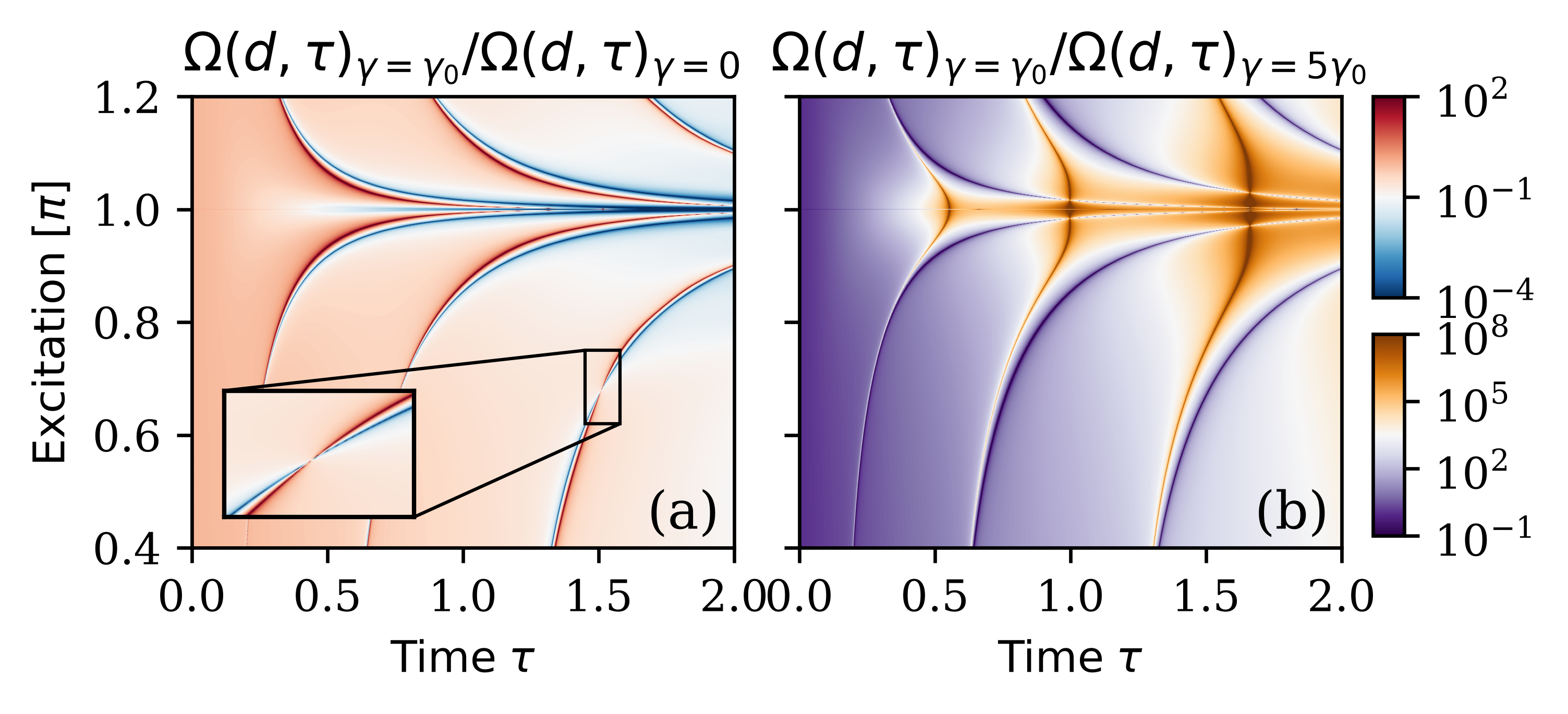}
    \caption{Ratios of the coherently scattered light $|\Omega(d,\tau)|^2$ for different incoherent decay rates. The left panel shows the ratio of the intensities for  
    $\gamma = \gamma_0$ to that of the non-decaying limit, $\gamma = 0$. The right panel shows the corresponding ratio to the strong-decay limit $\gamma = 5\gamma_0$ (right). In both cases, the results are shown as function of time and of excitation pulse 
    area. The  target thickness is $5\,\mu\mathrm{m}$. The color bars indicate 
    the ratios on logarithmic scales. 
    In the left panel, a crossover is visible around $\mathcal{A} = 0.7\pi$, and one example is magnified in the inset.  In the right panel, no such 
    crossing occurs.}
    \label{fig:decay_rate_dependent}
\end{figure}

We therefore conclude that the two approximate analytical models together explain the entire range of parameters. The breakdown of the pendulum model near inversion further suggests that the spontaneous decay leads to characteristic modifications of the dynamics of the coherent forward scattering intensity, which is most pronounced around inversion. 

To further investigate this behavior, Fig.~\ref{fig:decay_rate_dependent} shows ratios of the coherent forward scattering intensity at the medium exit between two samples with different decay rates. The left panel (a) shows the ratio of results with $\gamma = \gamma_0$ to the case without decay $\gamma=0$, whereas the right panel (b) shows the ratio of results with $\gamma = \gamma_0$ to the case with stronger  decay $\gamma=5\gamma_0$.

The ratio in the left panel (a)  reveals characteristic deviations between the cases with and without spontaneous decay. At intermediate excitations $\mathcal{A}\approx 0.7\pi$, a crossing of the predicted times with minimum intensity is observed, highlighted by the inset with a magnification of the corresponding part of the plot. Around inversion, strong deviations appear due to the different asymptotic limits for $\mathcal{A}\to \pi$. 

The results in  (b) for weaker and stronger spontaneous decay do not exhibit the crossing of the minima as a function of the degree of excitation. Instead, the range of considerable deviations around inversion is extended to a wider range of pulse areas $\mathcal{A}$.

These results show that spontaneous decay crucially affects the coherent forward scattering amplitude in thicker targets with propagation effects at excitation beyond the LER.

\section{Time shifts of dynamical Bessel beats as a signature of nonlinear excitation} \label{section_nonlinearsignature}

\begin{figure}
    \centering
    \includegraphics[width=\columnwidth]{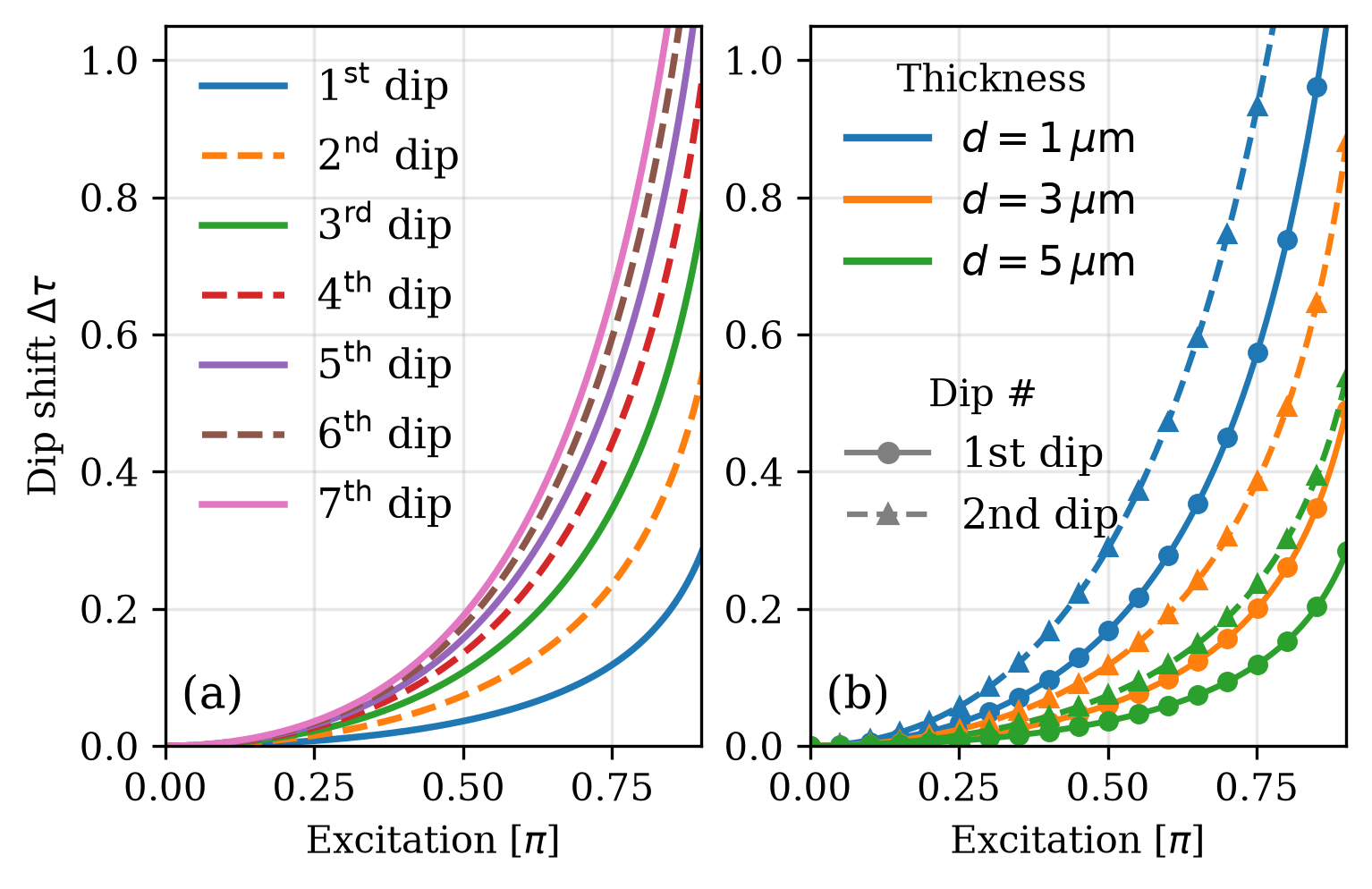}
    \caption{Time shifts of the Bessel minima (``dips'') as a function of excitation pulse 
    area. (a) Time shifts of the first seven minima in a target of fixed thickness  $5\,\mu\mathrm{m}$. (b) Time shifts of the first two minima for three target thicknesses, $1$, $3$, and     $5\,\mu\mathrm{m}$. The thickness is labeled by the line color, while the order of the minimum is indicated by the dot symbols. The increasing slope with excitation reflects the nonlinear, propagation-induced modification of the temporal response, while (b) shows that the effect is more pronounced in  thinner targets. }\label{fig:time_shift}
\end{figure}

In Fig.~\ref{fig:transitions} we found that the temporal positions of the minima in the coherently scattered intensity, the Bessel beats, exhibit a non-linear dependence on the degree of excitation. Towards inversion, an increase of excitation shifts the minima to later times. This suggests these shifts as an experimentally accessible signature for the degree of excitation of the nuclear ensemble.

However, at constant excitation, the shifts are also thickness-dependent, as expected from the response function in Eq.~\eqref{responsefunction}. To quantify both effects, we extracted the positions of the Bessel minima as a function of excitation, for several minima at a fixed thickness of $5\,\mu\mathrm{m}$ (Fig.~\ref{fig:time_shift}, left), and for the first two dips across three target thicknesses, $1$, $3$, and $5\,\mu\mathrm{m}$ (Fig.~\ref{fig:time_shift}, 
right). For definiteness, we label the Bessel minima (``dips'') according to their occurrence time, and denote their position in this sequence as their order. 

Two broader trends can be identified. First, for a given target with  fixed thickness [see panel (a)], the minima with higher order occurring at later times consistently shift more strongly than earlier ones with lower order. Second, at a fixed minimum order, thinner targets exhibit larger shifts than thicker ones. Together, these trends indicate that 
nonlinear time shifts are most pronounced in thin targets by tracking later 
beats. However, increasing the order and  decreasing the target thickness both lead to a later occurrence time of the Bessel minimum after the x-ray excitation, i.e., to reduced signal intensity. Therefore, for an experimental observation, an optimum must be found that balances the signal rate and the magnitude of the shift. The systematic dependence of the time shifts on both excitation and thickness therefore provides a practical experimental signature of nonlinear excitation for future Mössbauer forward-scattering setups beyond the LER~\cite{dominik_higherexcitation}.

\section{Discussion and Summary} \label{section_discussion}

In this work, we investigated nuclear dynamics and wave propagation in regimes extending 
well beyond the low-excitation limit, with particular emphasis on propagation effects, and the emergence of 
nonlinear effects near and above population inversion. Our analysis is mainly based on a numerical solution of the Maxwell--Bloch equations for the spatially resolved propagation. We complement the numerical studies with two analytical models derived in certain limiting cases of relevance, which together model the entire parameter space. This approach enabled us to systematically explore excitation regimes and target thicknesses that had previously been inaccessible to analytical treatments.

Earlier work by Wolff and Evers~\cite{WE23} developed theoretical tools to characterize 
coherent and incoherent scattering in the low-excitation regime (LER) and slightly 
beyond, but did not account for propagation in thick targets. Likewise, the classical 
study of Burnham and Chiao~\cite{BC69} addressed nonlinear dynamics up to population 
inversion, but restricted the analysis to times much shorter than the spontaneous decay 
time, effectively corresponding to the non-decaying limit $\gamma = 0$. The present work 
extends and unifies both approaches by incorporating full propagation dynamics, 
spontaneous decay, and excitation levels up to and beyond inversion.

In the respective limits, our approach reproduces the key finding of Ref.~\cite{WE23} that the ratio of coherent to incoherent scattering remains constant in time for thin targets in the LER. In this limit, a time-dependence of the ratio therefore is a direct signature for excitation beyond the linear case. 

Upon including propagation effects in thicker targets, the coherently and incoherently scattered light intensities exhibit the well-known Bessel-type dynamical intensity beats. Therefore, also their intensity ratios are modified by a corresponding time dependence. As a result, the diagnostic proposed in \cite{WE23} no longer distinguishes between linear and nonlinear excitation once propagation effects become significant.

To address this, we introduced and analyzed two generalized ratios, $S(\tau)$ 
and $D(\tau)$, which extend the diagnostic framework of \cite{WE23} to 
settings with propagation. While $S(\tau)$ relates the coherent signal to 
the incoherent emission at the target exit, $D(\tau)$ uses the total 
incoherent emission integrated over the full target thickness. Together, they 
provide access to different aspects of the propagation dynamics. 
At the onset of non-linear excitation, in thin targets, both ratios depend on the degree of excitation, mostly via their value. In thicker targets, $S(\tau)$ encodes the degree of excitation via the washing out of sharp intensity maxima with increasing degree of excitation. These intensity maxima arise due to minima in the excited-state population, which become less pronounced with increasing excitation. 

At intermediate degrees of excitation, i.e., beyond LER but below inversion, both ratios $S(\tau)$ and $D(\tau)$  offer clear signatures of the degree of excitation for all considered target thicknesses. Next to the washing out of sharp intensity maxima in $S(\tau)$, in particular a shift of the Bessel minima in time serves as a clear indication of the excitation in thicker targets. These effects can be understood in terms of the excited-state population $\rho_{ee}$ in the medium.

At high excitation around inversion, the shifts of the Bessel-type minima to later times is maximized. In this situation, the dependence of the system on the spontaneous decay rate is maximized. Interestingly, for the case of vanishing decay rate, an asymptotic shift to late times is predicted.  By contrast, with finite decay rates, the time at which minima occur remain finite.  In this regime, the model by Burnham and Chiao~\cite{BC69} breaks down. However, our second analytical model relying on a linearization of the equations of motion around inversion correctly predicts the position of the minima.

A subsequent analysis of the ratio of the time-dependent forward-scattering intensities for different decay rates revealed that the decay rate characteristically modifies the forward-scattering signal for all degrees of excitation. In particular, cross-over structures appear if a result with higher decay rate is scaled to a result with lower decay rate, in which the maxima and minima of the rates cross at an intermediate degree of excitation. This further highlights the role of incoherent emission for the coherently scattered forward radiation in thicker targets with propagation effects, and at excitation beyond the linear regime.

Finally, as an application, we showed that the thickness-dependent temporal shifts of the Bessel minima provide a signature of nonlinear excitation that is directly accessible in experiment. We extracted these shifts for several target thicknesses and demonstrated their systematic variation with pulse area. Interestingly,  the shifts become more pronounced for later Bessel minima and for thinner targets. 

With ongoing advances in x-ray sources, including higher brilliance, self-seeding, and 
state-of-the-art focusing techniques, excitation levels 
beyond the LER -- or even approaching inversion -- may eventually  become experimentally feasible~\cite{Shvydko2023,superradiance,single_shot,dominik_higherexcitation}. The framework developed here provides a tool to model such conditions, including the effects of propagation, decay, and strong nonlinearity. Due to the general nature of the theoretical analysis, our results can also be applied to other platforms in which the inversion conditions can be achieved experimentally in a more straightforward way.

\end{document}